# Elastic joint migration inversion using P- and S-wave vector reflectivities

**Rui Sun and Shaoping Lu**[*]

*School of Earth Sciences and Engineering, Sun Yat-sen University, Zhuhai, China*

[*]Corresponding author: lushaoping@mail.sysu.edu.cn

## ABSTRACT

In elastic full-waveform inversion (EFWI), the low-wavenumber components of the density model are often poorly constrained by seismic data. We propose a two-dimensional elastic joint migration inversion (E-JMI) method based on vector reflectivity. The P- and S-wave vector reflectivities are explicitly incorporated into the elastic wave equations to characterize spatial variations in P- and S-wave impedances. The proposed method simultaneously inverts for P- and S-wave velocities and the horizontal and vertical components of both vector reflectivities. To balance the update scales of the six parameters and account for parameter coupling, we use data-domain random probes to estimate local blocks of the Gauss–Newton Hessian at each grid point. This strategy retains both intraparameter and interparameter curvature information without explicitly constructing the Jacobian matrix. The estimated blocks are then used to construct the initial inverse Hessian approximation for the limited-memory Broyden–Fletcher–Goldfarb–Shanno (L-BFGS) algorithm. Forward modeling on the Marmousi model produces nearly identical two-component seismograms using the reparameterized and conventional variable-density elastic wave equations. Compared with a conventional sequential workflow combining EFWI and elastic least-squares reverse time migration (E-LSRTM), E-JMI reduces parameter crosstalk in a three-anomaly experiment. In the Marmousi experiment, E-JMI yields deep velocity estimates that more closely match the true model along the selected profiles and produces clearer images of the steeply dipping boundaries on both sides of the low-S-wave-velocity anomaly. These results demonstrate that the proposed method enables simultaneous recovery of velocity structures and imaging of reflection interfaces within a unified inversion framework.

## INTRODUCTION

Full-waveform inversion (FWI) is a key method for velocity model building in seismic exploration, providing high-resolution estimates of subsurface parameters by fitting observed seismic waveforms (Tarantola, 1984; Virieux and Operto, 2009). Elastic full-waveform inversion (EFWI) accounts for P-waves, S-waves, and their mode conversions in waveform fitting, enabling simultaneous inversion for P-wave velocity, S-wave velocity, and density (Tarantola, 1986; Wang et al., 2016). The combined use of these elastic properties facilitates the characterization of lithology and fluid properties in hydrocarbon reservoirs (Castagna et al., 1985; Batzle and Wang, 1992).

Compared with acoustic modeling, elastic modeling can improve the reliability of P-wave velocity estimates (Calderón Agudo et al., 2018) and provide additional imaging information through converted waves. EFWI jointly exploits PP reflections and PS converted waves to provide additional constraints on S-wave velocity estimation. Liu et al. (2025) demonstrated that applying EFWI to sparse ocean-bottom node (OBN) data yields better-focused images of salt boundaries and more continuous subsalt reflections.

Early studies using multi-offset and land reflection data demonstrated the potential of elastic waveform inversion to recover velocity structures and P- and S-wave impedances (Mora, 1987; Crase et al., 1992). Subsequent applications to multicomponent ocean-bottom data from the Alba and Valhall fields and the Gulf of Mexico further demonstrated the feasibility of building P- and S-wave velocity models from such data (Sears et al., 2008; Sears et al., 2010; Prieux et al., 2013; Vigh et al., 2014).

The inverted elastic properties can also be used for reservoir interpretation. For example, Pan et al. (2018b) identified heavy-oil reservoir intervals based on low P- to S-wave velocity ratio and Poisson’s ratio derived from the inversion results.

Seismic waveforms provide limited constraints on the low-wavenumber components of density, making it difficult to recover the full density model directly through EFWI (Jeong et al., 2012; Sun et al., 2017; Macesanu et al., 2026). In a conventional workflow, EFWI is typically performed under the constant-density assumption to estimate P- and S-wave velocities. The resulting velocity models are then held fixed as background models for elastic least-squares reverse time migration (E-LSRTM) to recover reflection structures (Feng and Schuster, 2017; Qu et al., 2018). However, when subsurface density variations are significant, velocity updates may partially absorb waveform discrepancies caused by density variations (Jeong et al., 2012). The resulting velocity errors propagate into the subsequent migration process, affecting the positioning and focusing of reflection interfaces (Feng and Schuster, 2017; Qu et al., 2018).

An alternative is to parameterize the elastic wave equations in terms of impedance or reflectivity (Huang et al., 2025a; Huang et al., 2026; Macesanu et al., 2026). Building on this approach, we use P- and S-wave vector reflectivities to characterize local variations in both impedances without explicitly recovering the full density model. We update both velocities and both vector reflectivities simultaneously within a unified waveform objective function. This allows reflected waveforms to constrain reflection structures while also contributing to background velocity updates, thereby mitigating the impact of velocity errors on imaging results (Mora, 1989; Berkhout, 2014; Wu et al., 2024). Furthermore, traveltime and amplitude information from different wave modes and offsets provides complementary constraints on velocities and reflection structures, helping distinguish between combinations of velocity and interface depth that produce similar reflection traveltimes and improving the identifiability of both parameter classes (Mora, 1989; Pan et al., 2018a; Qu and Verschuur, 2023).

However, parameter crosstalk remains one of the most challenging issues in multiparameter joint inversion. With limited frequency bandwidth and acquisition aperture, perturbations in different elastic parameters may produce similar waveform variations. Consequently, the same waveform residual can drive updates in multiple parameters, causing a true anomaly in one parameter to appear as a spurious response in other parameter models.

To mitigate these spurious responses, staged inversion determines the order of parameter updates based on how well each parameter is constrained, whereas wavefield decomposition exploits information from specific wave modes in gradient computation. Jeong et al. (2012) first inverted for the Lamé parameters at fixed density. They then used the velocities derived from this first stage to initialize a joint inversion for the Lamé parameters and density. Xu and McMechan (2014) assigned different step lengths to individual parameters, whereas Ren and Liu (2016) combined a multistep-length update strategy with wavefield separation.

Wang and Cheng (2017) constructed gradients for P- and S-wave velocities through mode decomposition, whereas Zhong et al. (2022) directly obtained separated adjoint P- and S-wavefields using decoupled wave equations, reducing the interference of mismatched wave modes in the respective velocity updates. For OBN data, Wu et al. (2025) further combined an improved S-wave velocity gradient with a staged update strategy to improve velocity estimates using multicomponent data.

Staged updates and wavefield decomposition rely on the sensitivity of observed waveforms to individual parameters. An alternative model parameterization can also improve the distinguishability of different parameter responses. Köhn et al. (2012) compared several parameterizations, including those based on Lamé parameters, velocities, and impedances. Kamath and Tsvankin (2016) and Oh and Alkhalifah (2016) analyzed parameter identifiability using scattering radiation patterns. He et al. (2018) and Pan et al. (2019) further showed that the ability to distinguish between parameters also depends on acquisition geometry and wave modes.

Regarding crosstalk between velocity and reflection structures, Mora (1989) associated transmission and reflection information with tomography and migration, respectively, and Xu et al. (2012) used reflected waveforms to constrain the smooth background velocity. Berkhout (2014) parameterized propagation velocity and reflectivity separately in joint migration inversion (JMI), and Qu et al. (2019) further constrained velocity updates using directional total variation.

Whitmore et al. (2020) explicitly introduced acoustic vector reflectivity into the two-way wave equation. Based on this formulation, Yang et al. (2021) and Wu et al. (2024) developed joint inversion methods for acoustic velocity and vector reflectivity. Macesanu et al. (2026) reformulated the elastic wave equations in terms of the P-wave impedance gradient. Huang et al. (2025a, 2026) jointly inverted for P-wave velocity and P-wave vector reflectivity and employed wavenumber separation to make the respective gradients more sensitive to background velocity and reflection structures. When this parameterization is extended to the joint inversion of P- and S-wave properties, both vector reflectivities and the logarithmic gradients of the corresponding velocities enter the stress update equations and may therefore produce overlapping waveform responses.

The sensitivity overlap that persists after reparameterization can be analyzed in terms of the second-order curvature of the waveform objective function. In the vicinity of the current model, the change in the gradient induced by model perturbations can be approximated by the product of the Hessian matrix and a vector comprising perturbations in all parameter classes. The gradient change for a given parameter class is therefore a superposition of contributions from perturbations in all parameter classes. The off-diagonal blocks of the Hessian describe how perturbations in other parameters affect the gradient of a given parameter, revealing the mechanism underlying parameter crosstalk.

For a least-squares misfit, let $J_a$ and $J_b$ denote the Jacobians of the predicted data with respect to parameters $a$ and $b$, respectively. The corresponding off-diagonal block $J_a^{\mathsf{T}} J_b$ of the Gauss–Newton Hessian measures the overlap of the two linearized data sensitivities. Innanen (2014) related the interparameter blocks of the inverse Hessian in reflection waveform inversion to amplitude variation with offset (AVO), and Pan et al. (2018a) quantified parameter leakage through the action of the interparameter blocks and developed a gradient correction accordingly. Incorporating accurate interparameter curvature information into the joint inversion can help mitigate such leakage. The effectiveness of this correction depends on how well the data constrain each parameter and how accurately the curvature and its inverse are approximated.

Incorporating interparameter curvature information into model updates requires an approximate solution of the Gauss–Newton system at an acceptable computational cost. Pratt et al. (1998) investigated Gauss–Newton and full Newton updates in the frequency domain. Sheen et al. (2006) used a regularized approximate Hessian to compute update directions for time-domain elastic inversion, and Métivier et al. (2013) implemented a matrix-free truncated Newton method using Hessian–vector products. In elastic inversion, Sun et al. (2017) jointly estimated velocities and density using a truncated Gauss–Newton method, reducing the imprint of velocity errors on density images in synthetic experiments.

To reduce the computational cost of repeatedly solving the global system, Wang et al. (2016) constructed pointwise pseudo-Hessian blocks using virtual sources in the frequency domain. These blocks retain interparameter terms, such as velocity–density coupling, at each grid point, and their damped inverses are used to correct the gradients. Zu et al. (2026) fitted inverse filters to Gauss–Newton curvature responses within local windows to account for the coupling between P- and S-wave velocities.

Dagnino et al. (2014) balanced the gradients through parameter scaling, whereas Liu et al. (2022) and Huang et al. (2025b) used diagonal Gauss–Newton curvature and a pseudo-Hessian, respectively, to precondition the limited-memory Broyden–Fletcher–Goldfarb–Shanno (L-BFGS) algorithm (Liu and Nocedal, 1989). For curvature estimation, Demanet et al. (2012) demonstrated how model-domain random probes can be used to construct an approximate inverse Hessian for wave-equation-based inversion.

We propose a two-dimensional elastic joint migration inversion (E-JMI) method based on vector reflectivity that simultaneously updates P- and S-wave velocities and the horizontal and vertical components of P- and S-wave vector reflectivities. We formulate a unified least-squares objective function using the two momentum components obtained by multiplying the recorded particle velocities by the density at each receiver and compute the sensitivities of all six parameter classes using the adjoint-state method (Plessix, 2006). To balance the update scales of the six parameters and mitigate parameter crosstalk, we use data-domain random probes to estimate local blocks of the Gauss–Newton Hessian at each grid point. These blocks retain both intraparameter curvature and interparameter coupling terms and are used to construct the initial inverse Hessian approximation for L-BFGS.

We first compare forward modeling results on the Marmousi model to verify the numerical consistency between the reparameterized and conventional variable-density elastic wave equations. We then compare the proposed method with a conventional sequential workflow combining EFWI and E-LSRTM on a two-dimensional three-anomaly model and a modified Marmousi model to evaluate parameter crosstalk and the recovery of velocity structures and reflection interfaces in complex geological settings, respectively. Compared with the sequential workflow, E-JMI reduces parameter crosstalk in the three-anomaly experiment and improves the recovery of deep velocity structures and locally steeply dipping reflectors in the Marmousi experiment.

# THEORY

## Vector reflectivity in the elastic wave equations

In a 2D isotropic medium, the first-order elastic wave equations in velocity–stress form are

$$
\left\{
\begin{array}{c}
\dfrac{\partial \tau_{xx}}{\partial t} = \rho V_p^2 \left( \dfrac{\partial v_x}{\partial x} + \dfrac{\partial v_z}{\partial z} \right) - 2\rho V_s^2 \dfrac{\partial v_z}{\partial z} + L_{xx}, \\
\dfrac{\partial \tau_{zz}}{\partial t} = \rho V_p^2 \left( \dfrac{\partial v_x}{\partial x} + \dfrac{\partial v_z}{\partial z} \right) - 2\rho V_s^2 \dfrac{\partial v_x}{\partial x} + L_{zz}, \\
\dfrac{\partial \tau_{xz}}{\partial t} = \rho V_s^2 \left( \dfrac{\partial v_x}{\partial z} + \dfrac{\partial v_z}{\partial x} \right) + L_{xz}, \\
\dfrac{\partial v_x}{\partial t} = \dfrac{1}{\rho} \left( \dfrac{\partial \tau_{xx}}{\partial x} + \dfrac{\partial \tau_{xz}}{\partial z} \right), \\
\dfrac{\partial v_z}{\partial t} = \dfrac{1}{\rho} \left( \dfrac{\partial \tau_{xz}}{\partial x} + \dfrac{\partial \tau_{zz}}{\partial z} \right).
\end{array}
\right. \tag{1}
$$

Following Macesanu et al. (2026), we write the horizontal and vertical components of particle velocity in terms of momentum per unit volume as

$$
v_x = \frac{v_x^0}{\rho}, \quad v_z = \frac{v_z^0}{\rho} \tag{2}
$$

Substituting equation (2) into equation (1) and applying the product rule gives

$$
\left\{
\begin{array}{c}
\dfrac{\partial \tau_{xx}}{\partial t} = V_p^2 \left[ \dfrac{\partial v_x^0}{\partial x} + \dfrac{\partial v_z^0}{\partial z} - v_x^0 \dfrac{\partial \ln \rho}{\partial x} - v_z^0 \dfrac{\partial \ln \rho}{\partial z} \right] - 2V_s^2 \left[ \dfrac{\partial v_z^0}{\partial z} - v_z^0 \dfrac{\partial \ln \rho}{\partial z} \right] + L_{xx} \\
\dfrac{\partial \tau_{zz}}{\partial t} = V_p^2 \left[ \dfrac{\partial v_x^0}{\partial x} + \dfrac{\partial v_z^0}{\partial z} - v_x^0 \dfrac{\partial \ln \rho}{\partial x} - v_z^0 \dfrac{\partial \ln \rho}{\partial z} \right] - 2V_s^2 \left[ \dfrac{\partial v_x^0}{\partial x} - v_x^0 \dfrac{\partial \ln \rho}{\partial x} \right] + L_{zz}, \\
\dfrac{\partial \tau_{xz}}{\partial t} = V_s^2 \left( \dfrac{\partial v_z^0}{\partial x} + \dfrac{\partial v_x^0}{\partial z} - v_x^0 \dfrac{\partial \ln \rho}{\partial z} - v_z^0 \dfrac{\partial \ln \rho}{\partial x} \right) + L_{xz}, \\
\dfrac{\partial v_x^0}{\partial t} = \dfrac{\partial \tau_{xx}}{\partial x} + \dfrac{\partial \tau_{xz}}{\partial z}, \\
\dfrac{\partial v_z^0}{\partial t} = \dfrac{\partial \tau_{xz}}{\partial x} + \dfrac{\partial \tau_{zz}}{\partial z}.
\end{array}
\right. \tag{3}
$$

Density now enters the stress equations only through its logarithmic gradient. The P-wave impedance $Z_{Vp} = \rho V_p$ and S-wave impedance $Z_{Vs} = \rho V_s$ satisfy the logarithmic identities

$$
\left\{
\begin{array}{l}
\ln Z_{Vs} = \ln \rho + \ln V_s \\
\ln Z_{Vp} = \ln \rho + \ln V_p
\end{array}
\right. \tag{4}
$$

Differentiating equation (4) with respect to the spatial coordinates yields

$$
\begin{cases}
\dfrac{\partial \ln \rho}{\partial x} = \dfrac{\partial \ln Z_{Vs}}{\partial x} - \dfrac{\partial \ln V_s}{\partial x} \\
\dfrac{\partial \ln \rho}{\partial z} = \dfrac{\partial \ln Z_{Vs}}{\partial z} - \dfrac{\partial \ln V_s}{\partial z} \\
\dfrac{\partial \ln \rho}{\partial x} = \dfrac{\partial \ln Z_{Vp}}{\partial x} - \dfrac{\partial \ln V_p}{\partial x} \\
\dfrac{\partial \ln \rho}{\partial z} = \dfrac{\partial \ln Z_{Vp}}{\partial z} - \dfrac{\partial \ln V_p}{\partial z}
\end{cases}
\tag{5}
$$

Extending the acoustic definition of Whitmore et al. (2020), we define the vector reflectivity for each wave mode as one-half the gradient of the logarithm of its impedance,

$$
\begin{cases}
\mathbf{R}^{Vs} = \dfrac{1}{2} \dfrac{\nabla Z_{Vs}}{Z_{Vs}} = \dfrac{1}{2} \nabla \left[ \ln Z_{Vs} \right] \\
\mathbf{R}^{Vp} = \dfrac{1}{2} \dfrac{\nabla Z_{Vp}}{Z_{Vp}} = \dfrac{1}{2} \nabla \left[ \ln Z_{Vp} \right]
\end{cases}
\tag{6}
$$

Substituting equations (5) and (6) into equation (3) yields

$$
\left\{
\begin{array}{c}
\dfrac{\partial \tau_{xx}}{\partial t} = V_p^2 \left[ \dfrac{\partial v_x^0}{\partial x} + \dfrac{\partial v_z^0}{\partial z} - v_x^0 \left( 2R_x^{Vp} - \dfrac{\partial \ln(Vp)}{\partial x} \right) - v_z^0 \left( 2R_z^{Vp} - \dfrac{\partial \ln(Vp)}{\partial z} \right) \right] - 2V_s^2 \left[ \dfrac{\partial v_z^0}{\partial z} - v_z^0 \left( 2R_z^{Vs} - \dfrac{\partial \ln(Vs)}{\partial z} \right) \right] + L_{xx} \\
\dfrac{\partial \tau_{zz}}{\partial t} = V_p^2 \left[ \dfrac{\partial v_x^0}{\partial x} + \dfrac{\partial v_z^0}{\partial z} - v_x^0 \left( 2R_x^{Vp} - \dfrac{\partial \ln(Vp)}{\partial x} \right) - v_z^0 \left( 2R_z^{Vp} - \dfrac{\partial \ln(Vp)}{\partial z} \right) \right] - 2V_s^2 \left[ \dfrac{\partial v_x^0}{\partial x} - v_x^0 \left( 2R_x^{Vs} - \dfrac{\partial \ln(Vs)}{\partial x} \right) \right] + L_{zz}, \\
\dfrac{\partial \tau_{xz}}{\partial t} = V_s^2 \left( \dfrac{\partial v_z^0}{\partial x} + \dfrac{\partial v_x^0}{\partial z} - 2v_x^0 R_z^{Vs} - 2v_z^0 R_x^{Vs} + v_x^0 \dfrac{\partial \ln(Vs)}{\partial z} + v_z^0 \dfrac{\partial \ln(Vs)}{\partial x} \right) + L_{xz}, \\
\dfrac{\partial v_x^0}{\partial t} = \dfrac{\partial \tau_{xx}}{\partial x} + \dfrac{\partial \tau_{xz}}{\partial z}, \\
\dfrac{\partial v_z^0}{\partial t} = \dfrac{\partial \tau_{xz}}{\partial x} + \dfrac{\partial \tau_{zz}}{\partial z}.
\end{array}
\right.
\tag{7}
$$

In equation (7), the two velocities and the four components of vector reflectivity enter the stress equations explicitly.

For compactness, we define

$$
\begin{cases}
E_{xx}^{Vp} = \left[ \dfrac{\partial v_x^0}{\partial x} - v_x^0 \left( 2R_x^{Vp} - \dfrac{\partial \ln(Vp)}{\partial x} \right) \right] \\
E_{zz}^{Vp} = \left[ \dfrac{\partial v_z^0}{\partial z} - v_z^0 \left( 2R_z^{Vp} - \dfrac{\partial \ln(Vp)}{\partial z} \right) \right] \\
E_{xx}^{Vs} = \left[ \dfrac{\partial v_x^0}{\partial x} - v_x^0 \left( 2R_x^{Vs} - \dfrac{\partial \ln(Vs)}{\partial x} \right) \right] \\
E_{zz}^{Vs} = \left[ \dfrac{\partial v_z^0}{\partial z} - v_z^0 \left( 2R_z^{Vs} - \dfrac{\partial \ln(Vs)}{\partial z} \right) \right] \\
E_{xz}^{Vs} = \left[ \dfrac{\partial v_x^0}{\partial z} - v_x^0 \left( 2R_z^{Vs} - \dfrac{\partial \ln(Vs)}{\partial z} \right) \right] \\
E_{zx}^{Vs} = \left[ \dfrac{\partial v_z^0}{\partial x} - v_z^0 \left( 2R_x^{Vs} - \dfrac{\partial \ln(Vs)}{\partial x} \right) \right]
\end{cases}
\tag{8}
$$

The system in equation (7) then reduces to

$$
\begin{cases}
\dfrac{\partial \tau_{xx}}{\partial t} = V_p^2 \left( E_{xx}^{Vp} + E_{zz}^{Vp} \right) - 2V_s^2 E_{zz}^{Vs} + L_{xx} \\
\dfrac{\partial \tau_{zz}}{\partial t} = V_p^2 \left( E_{xx}^{Vp} + E_{zz}^{Vp} \right) - 2V_s^2 E_{xx}^{Vs} + L_{zz}, \\
\dfrac{\partial \tau_{xz}}{\partial t} = V_s^2 \left( E_{xz}^{Vs} + E_{zx}^{Vs} \right) + L_{xz}, \\
\dfrac{\partial v_x^0}{\partial t} = \dfrac{\partial \tau_{xx}}{\partial x} + \dfrac{\partial \tau_{xz}}{\partial z}, \\
\dfrac{\partial v_z^0}{\partial t} = \dfrac{\partial \tau_{xz}}{\partial x} + \dfrac{\partial \tau_{zz}}{\partial z}.
\end{cases} \tag{9}
$$

## Sensitivity kernels for the six model parameters

We estimate the velocities and vector reflectivities by minimizing the sum of the squared residuals in the two components of momentum. The objective function is

$$
J = \frac{1}{2} \left\| v_x^0 - dobs_x \right\|_2^2 + \frac{1}{2} \left\| v_z^0 - dobs_z \right\|_2^2 \tag{10}
$$

At the receivers, $v_x^0$ and $v_z^0$ are the modeled horizontal and vertical momentum components, and $dobs_x$ and $dobs_z$ are their observed counterparts. Because the receivers record particle velocity, we multiply both recorded components by the known density at each receiver as prescribed by equation (2).

Following Plessix (2006), we introduce five Lagrange multipliers $p_{xx}, p_{zz}, p_{xz}, \eta_x, \eta_z$, one for each equation in system (9). Stationarity of the Lagrangian with respect to the state variables $\tau_{xx}, \tau_{zz}, \tau_{xz}, v_x^0, v_z^0$ yields the adjoint equations

$$
\begin{cases}
\dfrac{\partial p_{xx}}{\partial t} - \dfrac{\partial \eta_x}{\partial x} = 0, \\
\dfrac{\partial p_{zz}}{\partial t} - \dfrac{\partial \eta_z}{\partial z} = 0, \\
\dfrac{\partial p_{xz}}{\partial t} - \dfrac{\partial \eta_x}{\partial z} - \dfrac{\partial \eta_z}{\partial x} = 0, \\
\dfrac{\partial \eta_x}{\partial t} - \left( V_p^2 p_{xx} A_x^{Vp} + \dfrac{\partial V_p^2 p_{xx}}{\partial x} \right) - \left[ V_p^2 p_{zz} A_x^{Vp} + \dfrac{\partial V_p^2 p_{zz}}{\partial x} \right] + \left( 2V_s^2 p_{zz} A_x^{Vs} + \dfrac{\partial 2V_s^2 p_{zz}}{\partial x} \right) - \left( \dfrac{\partial V_s^2 p_{xz}}{\partial z} + V_s^2 p_{xz} A_z^{Vs} \right) = v_x^0 - dobs_x, \\
\dfrac{\partial \eta_z}{\partial t} - \left( V_p^2 p_{zz} A_z^{Vp} + \dfrac{\partial V_p^2 p_{zz}}{\partial z} \right) - \left[ V_p^2 p_{xx} A_z^{Vp} + \dfrac{\partial V_p^2 p_{xx}}{\partial z} \right] + \left( 2V_s^2 p_{xx} A_z^{Vs} + \dfrac{\partial 2V_s^2 p_{xx}}{\partial z} \right) - \left( \dfrac{\partial V_s^2 p_{xz}}{\partial x} + V_s^2 p_{xz} A_x^{Vs} \right) = v_z^0 - dobs_z.
\end{cases} \tag{11}
$$

Here, the coefficients of the adjoint stresses are

$$
\begin{cases}
A_x^{Vp} = 2R_x^{Vp} - \dfrac{\partial \ln(Vp)}{\partial x} \\
A_z^{Vp} = 2R_z^{Vp} - \dfrac{\partial \ln(Vp)}{\partial z} \\
A_x^{Vs} = 2R_x^{Vs} - \dfrac{\partial \ln(Vs)}{\partial x} \\
A_z^{Vs} = 2R_z^{Vs} - \dfrac{\partial \ln(Vs)}{\partial z}
\end{cases} \tag{12}
$$

The resulting sensitivity kernels for the four components of vector reflectivity and the two velocities are：

$$
\left\{
\begin{aligned}
K_{R_x^{Vp}} &= -2V_p^2 \int_{t=0}^{t\max} v_x^0 \cdot \left( p_{zz} + p_{xx} \right) dt \\
K_{R_z^{Vp}} &= -2V_p^2 \int_{t=0}^{t\max} v_z^0 \cdot \left( p_{zz} + p_{xx} \right) dt \\
K_{R_x^{Vs}} &= V_s^2 \int_{t=0}^{t\max} 4p_{zz} \cdot v_x^0 - 2p_{xz} \cdot v_z^0 dt \\
K_{R_z^{Vs}} &= V_s^2 \int_{t=0}^{t\max} 4p_{xx} \cdot v_z^0 - 2p_{xz} \cdot v_x^0 dt \\
K_{V_p} &= \int_{t=0}^{t\max} 2V_p \cdot \left( E_{xx}^{Vp} + E_{zz}^{Vp} \right) \cdot \left( p_{xx} + p_{zz} \right) - \frac{1}{V_p} \left[ \frac{\partial V_p^2 \cdot v_x^0 \cdot \left( p_{xx} + p_{zz} \right)}{\partial x} + \frac{\partial V_p^2 \cdot v_z^0 \cdot \left( p_{xx} + p_{zz} \right)}{\partial z} \right] dt \\
K_{V_s} &= \int_{t=0}^{t\max} 2V_s \cdot \left( E_{xz}^{Vs} + E_{zx}^{Vs} \right) \cdot p_{xz} - \frac{1}{V_s} \left[ \frac{\partial V_s^2 \cdot \left( v_x^0 \cdot p_{xz} - 2v_z^0 \cdot p_{xx} \right)}{\partial z} + \frac{\partial V_s^2 \cdot \left( v_z^0 \cdot p_{xz} - 2v_x^0 \cdot p_{zz} \right)}{\partial x} \right] - 4V_s \cdot \left( E_{zz}^{Vs} \cdot p_{xx} + E_{xx}^{Vs} \cdot p_{zz} \right) dt
\end{aligned}
\right. \tag{13}
$$

## Local block preconditioning for L-BFGS

Although most of the energy of the Hessian matrix is concentrated along its main diagonal, retaining only the diagonal entries, as in equation (14), is insufficient for multiparameter joint inversion.

$$
\begin{pmatrix}
\mathrm{diag}\left(\mathbf{A}_1^\mathsf{T}\mathbf{A}_1\right) & \mathbf{0} & \mathbf{0} & \mathbf{0} & \mathbf{0} & \mathbf{0} \\
\mathbf{0} & \mathrm{diag}\left(\mathbf{A}_2^\mathsf{T}\mathbf{A}_2\right) & \mathbf{0} & \mathbf{0} & \mathbf{0} & \mathbf{0} \\
\mathbf{0} & \mathbf{0} & \mathrm{diag}\left(\mathbf{A}_3^\mathsf{T}\mathbf{A}_3\right) & \mathbf{0} & \mathbf{0} & \mathbf{0} \\
\mathbf{0} & \mathbf{0} & \mathbf{0} & \mathrm{diag}\left(\mathbf{A}_4^\mathsf{T}\mathbf{A}_4\right) & \mathbf{0} & \mathbf{0} \\
\mathbf{0} & \mathbf{0} & \mathbf{0} & \mathbf{0} & \mathrm{diag}\left(\mathbf{A}_5^\mathsf{T}\mathbf{A}_5\right) & \mathbf{0} \\
\mathbf{0} & \mathbf{0} & \mathbf{0} & \mathbf{0} & \mathbf{0} & \mathrm{diag}\left(\mathbf{A}_6^\mathsf{T}\mathbf{A}_6\right)
\end{pmatrix}. \tag{14}
$$

The matrices $\mathbf{A}_1$ through $\mathbf{A}_6$ are the Jacobians of the predicted data $\mathbf{d}_{\mathrm{cal}} = \left( v_z^0, v_x^0 \right)$. We order the model parameters as P- and S-wave velocities ($V_p$, $V_s$), the vertical and horizontal components of P-wave vector reflectivity ($R_z^{V_p}$, $R_x^{V_p}$), and the corresponding components of S-wave vector reflectivity ($R_z^{V_s}$, $R_x^{V_s}$). Thus, $\mathbf{A}_i = \dfrac{\partial \mathbf{d}_{\mathrm{cal}}}{\partial \mathbf{m}_i}$, where $\mathbf{m}_i$ denotes parameter $i$ in this sequence.

In constructing the Hessian approximation, we retain the diagonal entries of both the diagonal blocks $\mathbf{A}_i^\mathsf{T}\mathbf{A}_i$, and the off-diagonal blocks, such as $\mathbf{A}_i^\mathsf{T}\mathbf{A}_j \left( i \neq j \right)$. The latter characterize the local coupling between different model parameters at the same spatial location. Retaining only the main diagonal of the entire Hessian matrix neglects this coupling and limits the ability to suppress parameter crosstalk. Therefore, we retain the diagonal entries of all blocks and use them to construct the initial inverse Hessian approximation for L-BFGS as follows:

$$
\mathbf{H}_0^{\mathrm{GN}} =
\begin{pmatrix}
\mathrm{diag}\left(\mathbf{A}_1^\mathsf{T}\mathbf{A}_1\right) & \mathrm{diag}\left(\mathbf{A}_1^\mathsf{T}\mathbf{A}_2\right) & \mathrm{diag}\left(\mathbf{A}_1^\mathsf{T}\mathbf{A}_3\right) & \mathrm{diag}\left(\mathbf{A}_1^\mathsf{T}\mathbf{A}_4\right) & \mathrm{diag}\left(\mathbf{A}_1^\mathsf{T}\mathbf{A}_5\right) & \mathrm{diag}\left(\mathbf{A}_1^\mathsf{T}\mathbf{A}_6\right) \\
\mathrm{diag}\left(\mathbf{A}_2^\mathsf{T}\mathbf{A}_1\right) & \mathrm{diag}\left(\mathbf{A}_2^\mathsf{T}\mathbf{A}_2\right) & \mathrm{diag}\left(\mathbf{A}_2^\mathsf{T}\mathbf{A}_3\right) & \mathrm{diag}\left(\mathbf{A}_2^\mathsf{T}\mathbf{A}_4\right) & \mathrm{diag}\left(\mathbf{A}_2^\mathsf{T}\mathbf{A}_5\right) & \mathrm{diag}\left(\mathbf{A}_2^\mathsf{T}\mathbf{A}_6\right) \\
\mathrm{diag}\left(\mathbf{A}_3^\mathsf{T}\mathbf{A}_1\right) & \mathrm{diag}\left(\mathbf{A}_3^\mathsf{T}\mathbf{A}_2\right) & \mathrm{diag}\left(\mathbf{A}_3^\mathsf{T}\mathbf{A}_3\right) & \mathrm{diag}\left(\mathbf{A}_3^\mathsf{T}\mathbf{A}_4\right) & \mathrm{diag}\left(\mathbf{A}_3^\mathsf{T}\mathbf{A}_5\right) & \mathrm{diag}\left(\mathbf{A}_3^\mathsf{T}\mathbf{A}_6\right) \\
\mathrm{diag}\left(\mathbf{A}_4^\mathsf{T}\mathbf{A}_1\right) & \mathrm{diag}\left(\mathbf{A}_4^\mathsf{T}\mathbf{A}_2\right) & \mathrm{diag}\left(\mathbf{A}_4^\mathsf{T}\mathbf{A}_3\right) & \mathrm{diag}\left(\mathbf{A}_4^\mathsf{T}\mathbf{A}_4\right) & \mathrm{diag}\left(\mathbf{A}_4^\mathsf{T}\mathbf{A}_5\right) & \mathrm{diag}\left(\mathbf{A}_4^\mathsf{T}\mathbf{A}_6\right) \\
\mathrm{diag}\left(\mathbf{A}_5^\mathsf{T}\mathbf{A}_1\right) & \mathrm{diag}\left(\mathbf{A}_5^\mathsf{T}\mathbf{A}_2\right) & \mathrm{diag}\left(\mathbf{A}_5^\mathsf{T}\mathbf{A}_3\right) & \mathrm{diag}\left(\mathbf{A}_5^\mathsf{T}\mathbf{A}_4\right) & \mathrm{diag}\left(\mathbf{A}_5^\mathsf{T}\mathbf{A}_5\right) & \mathrm{diag}\left(\mathbf{A}_5^\mathsf{T}\mathbf{A}_6\right) \\
\mathrm{diag}\left(\mathbf{A}_6^\mathsf{T}\mathbf{A}_1\right) & \mathrm{diag}\left(\mathbf{A}_6^\mathsf{T}\mathbf{A}_2\right) & \mathrm{diag}\left(\mathbf{A}_6^\mathsf{T}\mathbf{A}_3\right) & \mathrm{diag}\left(\mathbf{A}_6^\mathsf{T}\mathbf{A}_4\right) & \mathrm{diag}\left(\mathbf{A}_6^\mathsf{T}\mathbf{A}_5\right) & \mathrm{diag}\left(\mathbf{A}_6^\mathsf{T}\mathbf{A}_6\right)
\end{pmatrix}. \tag{15}
$$

In time-domain inversion, explicitly constructing and storing the Jacobian matrix is computationally expensive. To address this issue, we use data-domain random probes to estimate the diagonal entries of each block of the Gauss–Newton Hessian without explicitly constructing the Jacobian matrix. We retain the diagonal entries of both diagonal and off-diagonal blocks to capture the local coupling between different model parameters at the same spatial location.

For a single shot, let $w$ be a random vector with as many entries as the two-component shot record. Each entry independently takes the value $+1$ or $-1$ with equal probability. The first and second moments are

$$\begin{cases} E[w] = 0 \\ E[ww^{\mathsf{T}}] = I. \end{cases} \tag{16}$$

In equation (16), $I$ is the identity matrix.

Let $\mathbf{A}_a = \dfrac{\partial \mathbf{d}_{\mathrm{cal}}}{\partial \mathbf{m}_a}$ denote the Jacobian matrix for parameter $a$. Using $w$ as the data-domain adjoint source, we obtain the responses $\mathbf{u}_a = \mathbf{A}_a^{\mathsf{T}} \mathbf{w}$ for all parameters through a single adjoint computation. For any two parameter classes $a$ and $b$, using the same random probe and the identity $E[\mathbf{u}_a \mathbf{u}_b^{\mathsf{T}}] = \mathbf{A}_a^{\mathsf{T}} \mathbf{A}_b$, we obtain:

$$\operatorname{diag}(\mathbf{H}_{ab}^{\mathrm{GN}}) = E[\mathbf{u}_a \odot \mathbf{u}_b] \tag{17}$$

The operator $\operatorname{diag}(\cdot)$ extracts the main diagonal of a matrix, and $\odot$ denotes elementwise multiplication. For $a = b$, the squared response at a grid point estimates the corresponding diagonal entry of the local matrix. For $a \neq b$, the product of the two responses at that point estimates the off-diagonal entry. In practice, we average the estimates over multiple independent random probes for each shot and then sum the results over all shots to estimate the diagonal entries of each block of the multishot Gauss–Newton Hessian.

We assemble the estimated diagonal entries of all blocks into a sparse Gauss–Newton Hessian approximation $\mathbf{H}_0^{\mathrm{GN}}$. We use its inverse as the initial inverse Hessian approximation for L-BFGS, i.e., $\left(\mathbf{H}_0\right)^{-1} = \left(\mathbf{H}_0^{\mathrm{GN}}\right)^{-1}$, to balance the update scales of different parameters and mitigate parameter crosstalk.

Each E-JMI iteration consists of five steps.

**1.** Solve equation (9) for the current model $\mathbf{p}_0 = \left(V_p, V_s, R_z^{V_p}, R_x^{V_p}, R_z^{V_s}, R_x^{V_s}\right)$ to obtain the horizontal and vertical momentum components $v_x^0$ and $v_z^0$, respectively.

**2.** Compute the misfit using equation (10). If $J < epsn$, return the current model and stop. Otherwise, form the two residuals $v_x^0 - dobs_x, v_z^0 - dobs_z$.

**3.** Use the residuals as adjoint sources and solve equation (11) with the coefficients in equation (12).

**4.** Evaluate the gradient $\mathbf{p} = \left(\dfrac{\partial J}{\partial V_p}, \dfrac{\partial J}{\partial V_s}, \dfrac{\partial J}{\partial R_z^{V_p}}, \dfrac{\partial J}{\partial R_x^{V_p}}, \dfrac{\partial J}{\partial R_z^{V_s}}, \dfrac{\partial J}{\partial R_x^{V_s}}\right)$ using equation (13). Estimate the local blocks in equation (15) by using data-domain random probes and compute its inverse. Apply the L-BFGS recursion to the gradient $\mathbf{p}$ with initial inverse Hessian $\left(\mathbf{H}_0^{\mathrm{GN}}\right)^{-1}$ to obtain the search vector $\tilde{\mathbf{p}}$.

**5.** Find the step length $\alpha$ by a line search. Update the model using $\mathbf{p}_0 = \mathbf{p}_0 - \alpha \cdot \tilde{\mathbf{p}}$ and repeat from step 1.

# NUMERICAL EXAMPLES

We first perform forward modeling on the Marmousi model to verify the numerical consistency between the vector-reflectivity-based and conventional variable-density elastic modeling methods. We then conduct synthetic inversion experiments on the three-anomaly and Marmousi models to compare the proposed simultaneous six-parameter inversion method with the conventional sequential workflow combining EFWI and E-LSRTM, in which EFWI is performed using the standard L-BFGS algorithm. We evaluate the performance of both methods in suppressing parameter crosstalk and recovering reflection structures.

To ensure a consistent comparison, both methods use the horizontal and vertical particle velocity components generated by conventional variable-density elastic modeling (equation (1)) as synthetic observed data. The density at the surface is assumed to be known in all experiments.

## Comparison of synthetic seismograms

To verify the numerical consistency of the elastic wave equations before and after reparameterization, we perform a forward modeling experiment on the Marmousi model. Figures 1(a)–(c) show the P-wave velocity, S-wave velocity, and density models, respectively. Figures 2(a)–(d) show the four components of the P- and S-wave vector reflectivities calculated from these models using equation (6). The model measures 2.84 km × 4.61 km and consists of 284 × 461 grid points with a grid spacing of 10 m in both directions. The density at the surface is assumed to be known. We solve both the vector-reflectivity-based elastic wave equations and the conventional variable-density isotropic elastic wave equations using a staggered-grid finite-difference scheme with tenth-order accuracy in space and second-order accuracy in time.

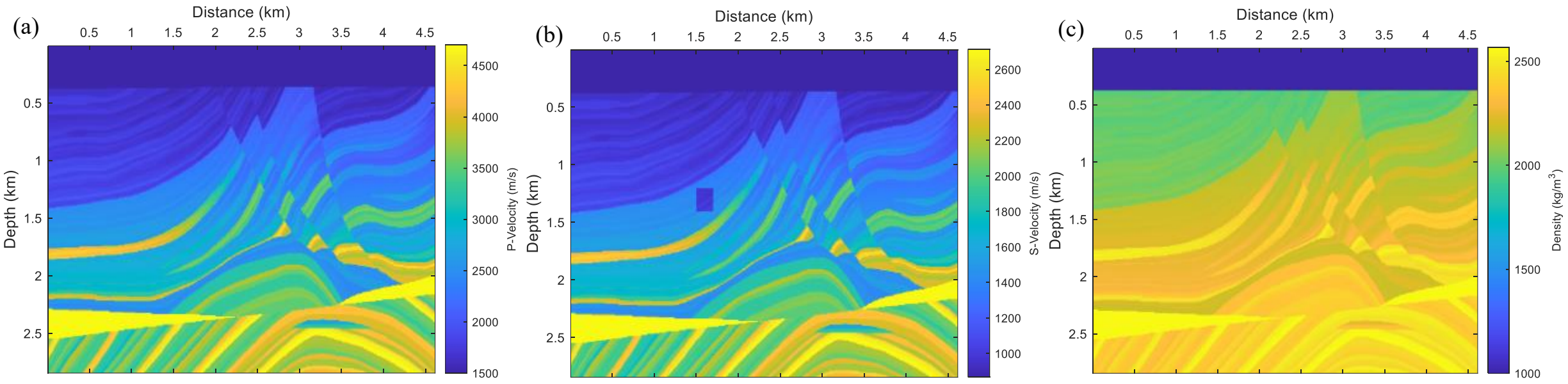

**Figure** 1**.** Marmousi model showing (a) P-wave velocity, (b) S-wave velocity, and (c) density.

To compare the forward modeling results of the two elastic wave equations, we place a single source at the center of the model ($x = 2.3$ km) and deploy 461 receivers along the surface at 10 m intervals starting from $x = 0$ m. We use a Ricker wavelet with a peak frequency of 20 Hz and a temporal sampling interval of 0.5 ms.

Figures 3(a)–(c) show the horizontal particle velocity seismograms computed using equations (1) and (9) and their difference, respectively. Figures 3(d)–(f) show the corresponding vertical particle velocity seismograms and their difference. Both the horizontal and vertical components computed using the two equations are nearly identical, with only minor differences [Figures 3(c) and 3(f)]. These results demonstrate the numerical equivalence of equations (1) and (9) under the discretization conditions used in this experiment.

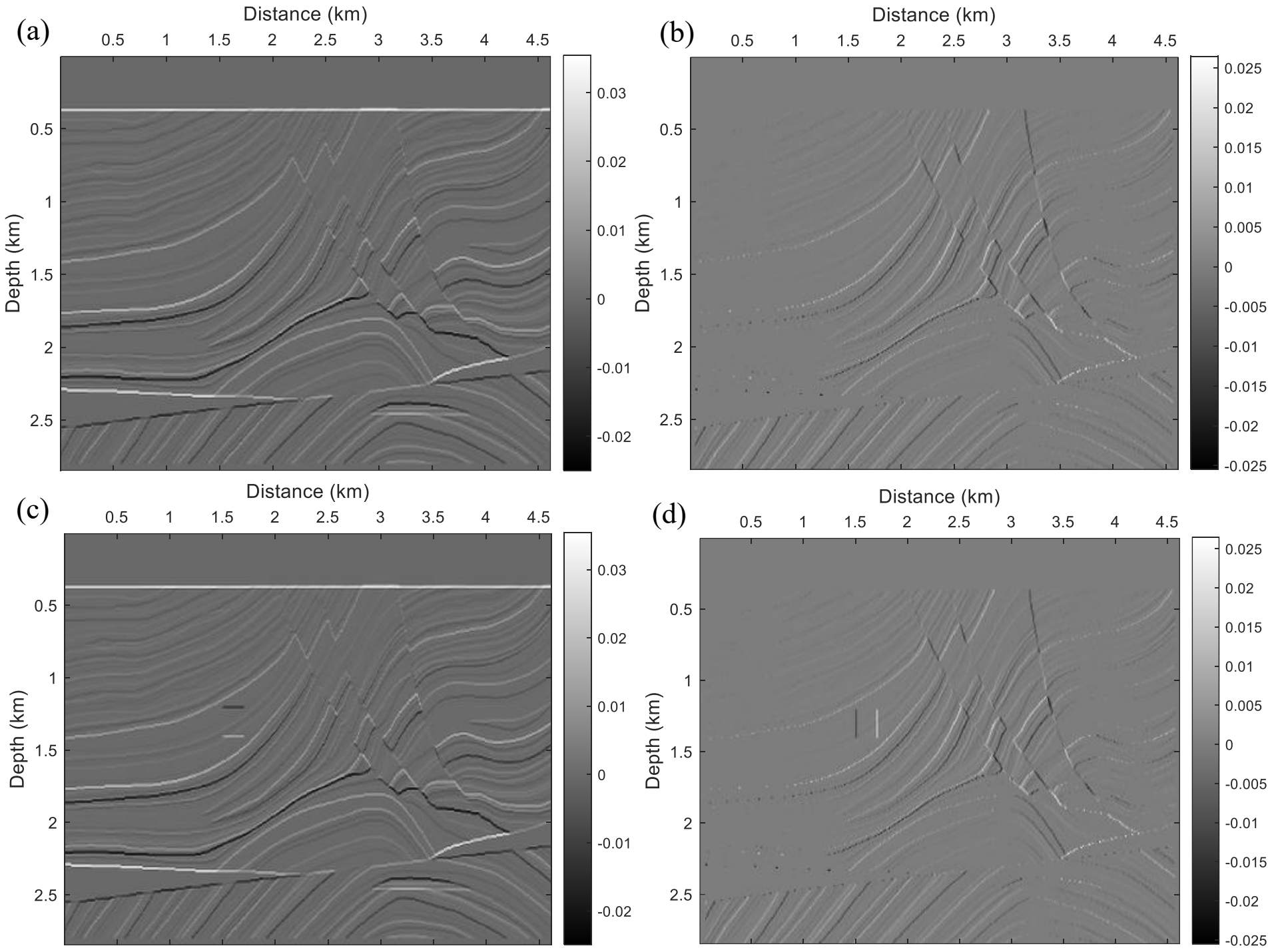

**Figure** 2**.** Vertical (left) and horizontal (right) components of (a, b) P-wave and (c, d) S-wave vector reflectivity computed from the model in Figure 1.

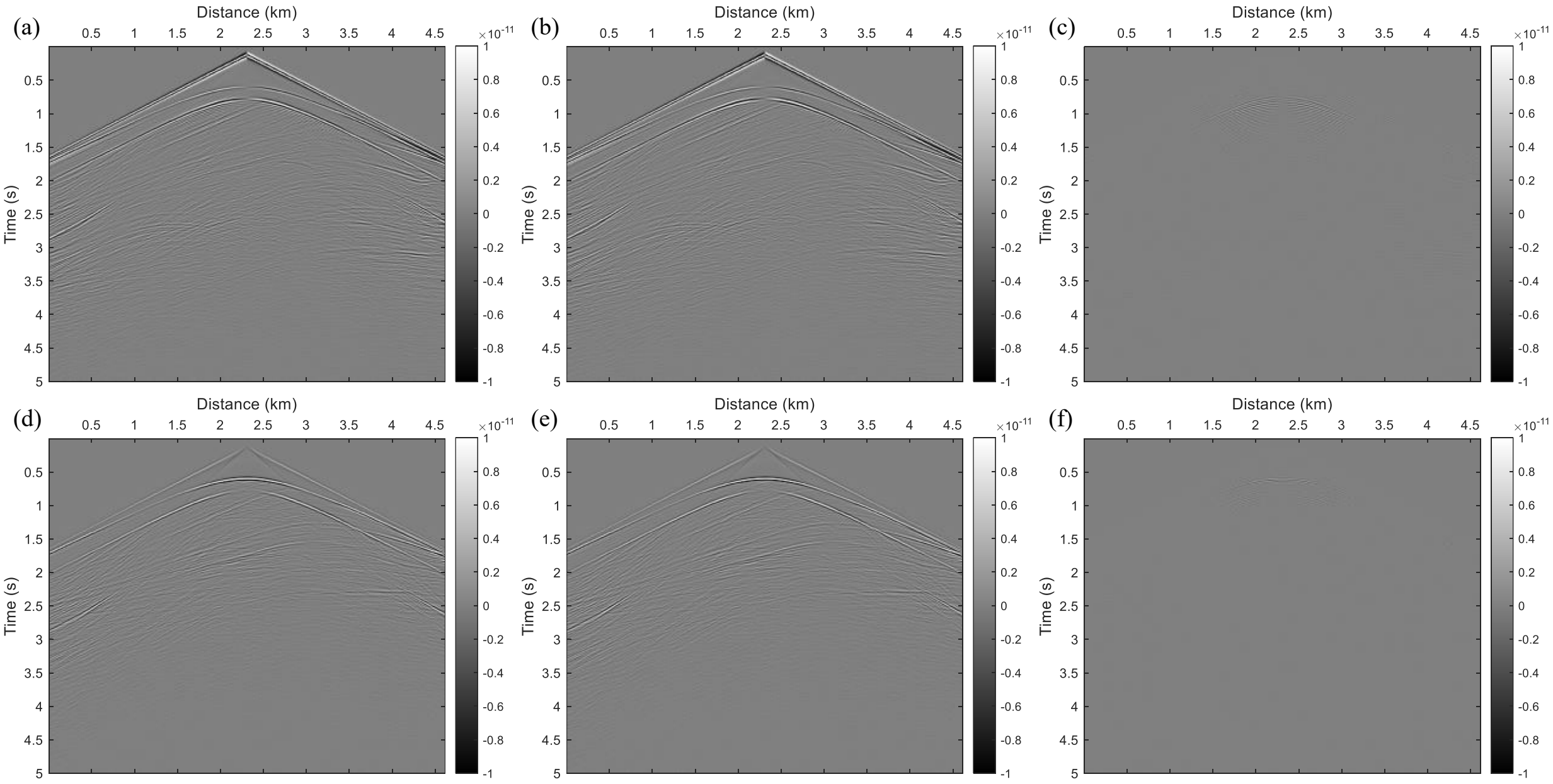

**Figure** 3**.** Particle-velocity shot gathers for the Marmousi model. The top row compares the horizontal components computed from (a) equation (1) and (b) equation (9), with (c) their difference. The bottom row shows the corresponding vertical components (d, e) and their difference (f).

## Parameter crosstalk in a three-anomaly model

In this experiment, we use a two-dimensional three-anomaly model to compare the proposed six-parameter E-JMI method with the conventional sequential workflow combining EFWI and E-LSRTM. We evaluate the effectiveness of simultaneously updating P- and S-wave velocities and vector reflectivities in suppressing parameter crosstalk.

As shown in Figures 4(a)–(c), the background values of P-wave velocity, density, and S-wave velocity are 3000 m/s, 2000 $kg/m^3$, and 2000 m/s, respectively. Each parameter model contains a circular anomaly with a radius of 150 m and a parameter value 10% higher than the background value. The three anomalies are spatially separated, allowing us to compare the inversion responses of different parameters at each anomaly location and identify potential parameter crosstalk. Figures 4(d)–(f) show the corresponding homogeneous initial models, and Figures 5(a)–(d) show the four components of the P- and S-wave vector reflectivities calculated from the true models.

The model measures 3.0 km × 3.0 km and consists of 151 × 151 grid points with a grid spacing of 20 m in both directions. Using the true P-wave velocity, S-wave velocity, and density models, we generate synthetic seismograms by solving the two-dimensional variable-density elastic wave equations with a tenth-order staggered-grid finite-difference scheme in space. We deploy 50 sources and 151 receivers along the surface at intervals of 60 m and 20 m, respectively. For each shot, all receivers record the horizontal and vertical particle velocity components, with a maximum source–receiver offset of 3.0 km. We use a Ricker wavelet with a peak frequency of 10 Hz, a temporal sampling interval of 1.5 ms, and a recording time of 3.40 s.

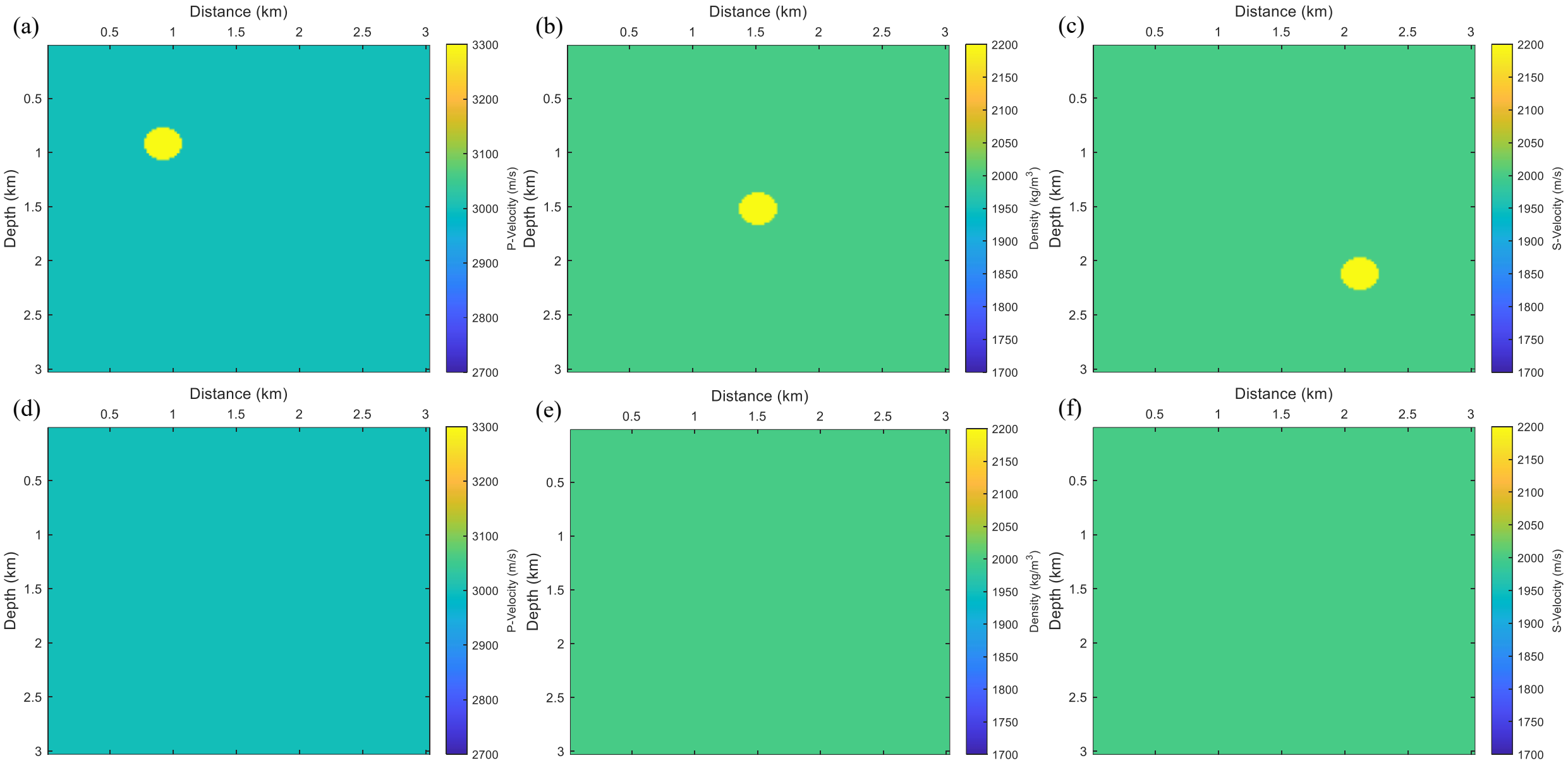

**Figure 4.** Three-anomaly model. The true (a) P-wave velocity, (b) density, and (c) S-wave velocity each contain a single circular anomaly. The corresponding initial models (d–f) are homogeneous.

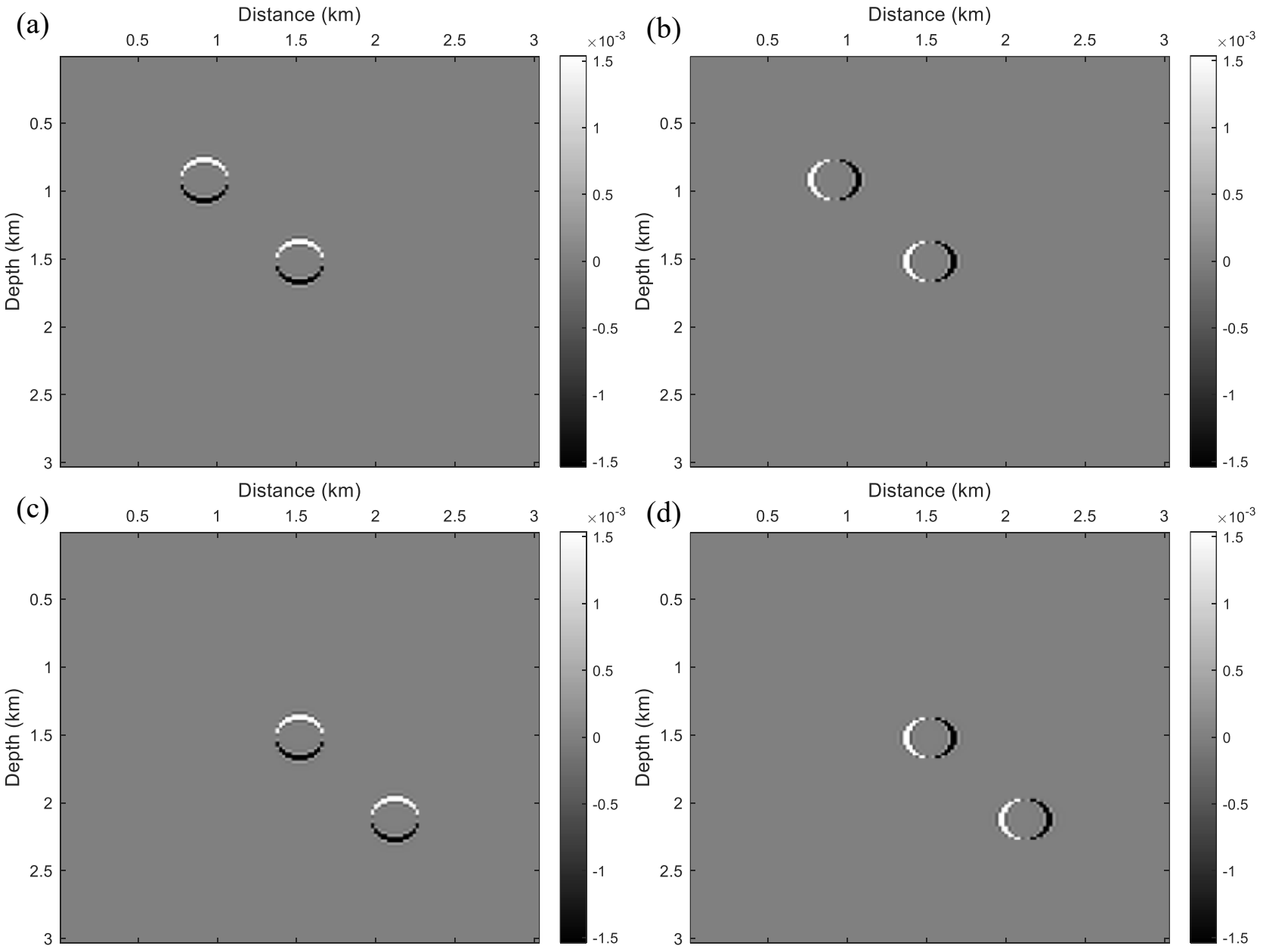

**Figure 5.** Vertical ($z$, left) and horizontal ($x$, right) components of (a, b) P-wave and (c, d) S-wave vector reflectivity for the true three-anomaly model.

For comparison, we adopt a conventional sequential workflow combining EFWI and elastic least-squares reverse time migration (E-LSRTM). In conventional EFWI, we hold the homogeneous background density fixed and update only P- and S-wave velocities. Both conventional EFWI and the proposed six-parameter E-JMI method employ the same multiscale inversion strategy, with successive low-pass cutoff frequencies of 3, 5, 8, 12, 15, and 20 Hz and 25 iterations at each frequency stage. At each stage, we apply the same sixth-order Butterworth low-pass filter to both the source wavelet and the observed data.

We then use the final P- and S-wave velocity models obtained from conventional EFWI as fixed background models for E-LSRTM. Using the source wavelet and observed data low-pass filtered at 20 Hz, we perform 30 iterations to recover the scalar P- and S-wave reflectivities $R_P$ and $R_S$.

Figure 6 shows the six-parameter E-JMI results obtained using the multiscale strategy. Figures 6(a)–(c) show the P-wave velocity and the vertical and horizontal components of the P-wave vector reflectivity, respectively. Figures 6(d)–(f) show the S-wave velocity and the vertical and horizontal components of the S-wave vector reflectivity, respectively. Compared with the true models in Figure 4, both inverted velocity models accurately recover the locations and shapes of their respective anomalies. Neither velocity model exhibits a pronounced spurious anomaly at the location of the other velocity anomaly, indicating that crosstalk between P- and S-wave velocities is suppressed. The spatial distributions of the four recovered vector reflectivity components are generally consistent with those of the true components in Figure 5 and clearly delineate the corresponding impedance contrasts.

Figure 7 shows the normalized residual curves for each frequency stage of E-JMI. Except for the first stage, each stage uses the inversion result from the preceding stage as its initial model. The normalized residual decreases substantially with iteration at every stage. These results demonstrate that E-JMI progressively improves waveform fitting while simultaneously recovering velocity anomalies and imaging reflection structures.

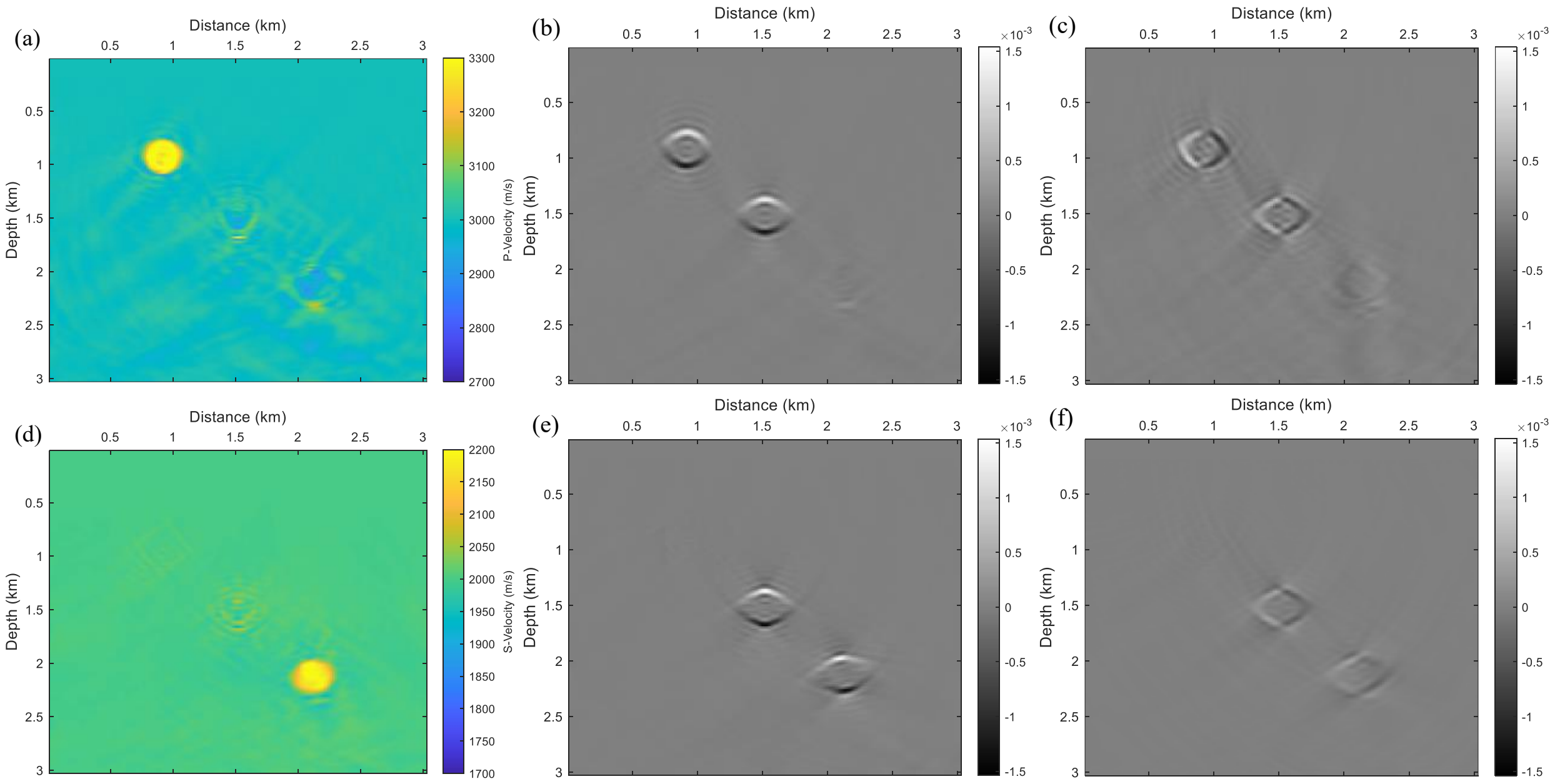

**Figure 6.** E-JMI results for the three-anomaly model. The top row shows (a) $V_P$ and the (b) vertical and (c) horizontal components of P-wave vector reflectivity. The bottom row shows (d) $V_S$ and the (e) vertical and (f) horizontal components of S-wave vector reflectivity.

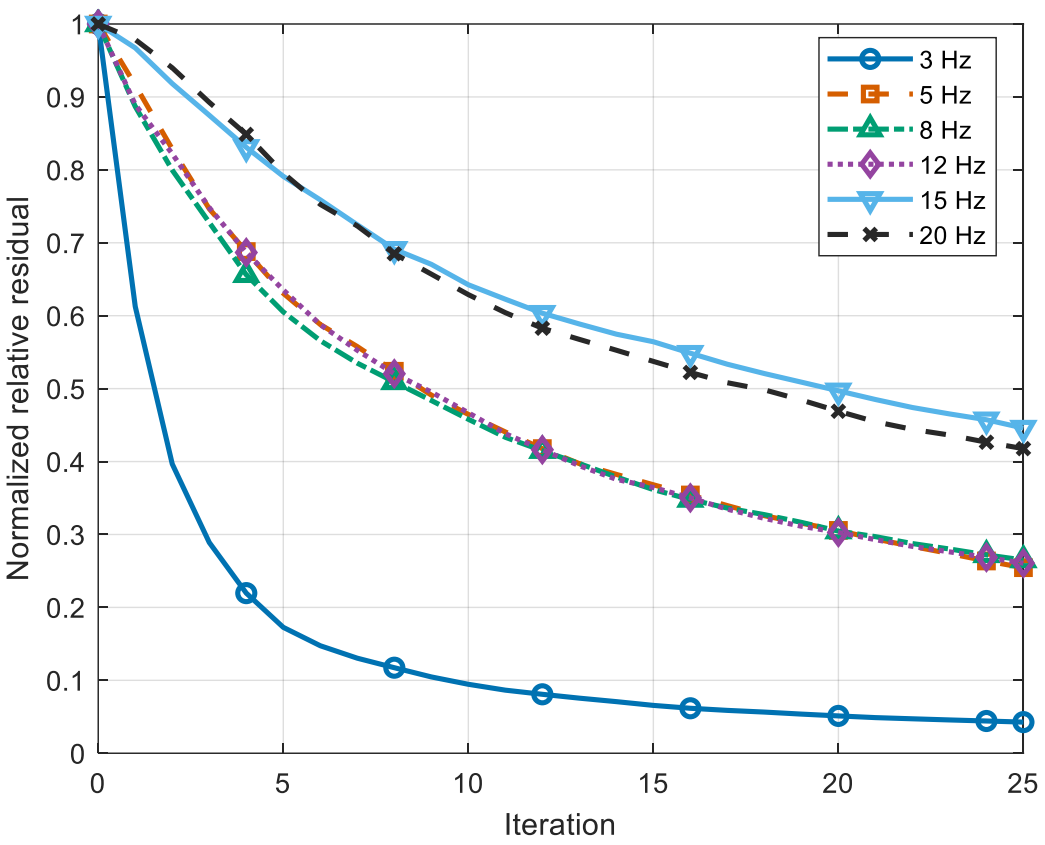

**Figure** 7**.** Convergence of E-JMI for the 2D three-anomaly model. Each curve tracks the normalized residual over one frequency stage.

Figure 8 shows the inversion results obtained using the conventional sequential workflow combining EFWI and E-LSRTM. Constant-density EFWI uses the same synthetic observed data and multiscale inversion strategy as E-JMI. Following velocity inversion, we perform 30 iterations of E-LSRTM to recover the scalar reflectivities, with the inverted P- and S-wave velocity models held fixed as background models. Figures 8(a) and 8(c) show the final P- and S-wave velocity models obtained from EFWI, respectively, and Figures 8(b) and 8(d) show the scalar P- and S-wave reflectivities obtained from E-LSRTM, respectively.

Because density is held fixed during EFWI, velocity updates partially absorb the waveform discrepancies caused by the density anomaly, producing pronounced spurious anomalies at the corresponding location in both velocity models. The subsequent E-LSRTM employs a linearized operator based on the Born approximation and keeps the background velocities fixed, preventing it from correcting the velocity errors inherited from EFWI. The steeply dipping boundaries indicated by the red arrows in Figure 8(d) are poorly imaged. In comparison, E-JMI employs nonlinear full-wavefield modeling and recovers these boundaries more clearly in the horizontal components of the vector reflectivities.

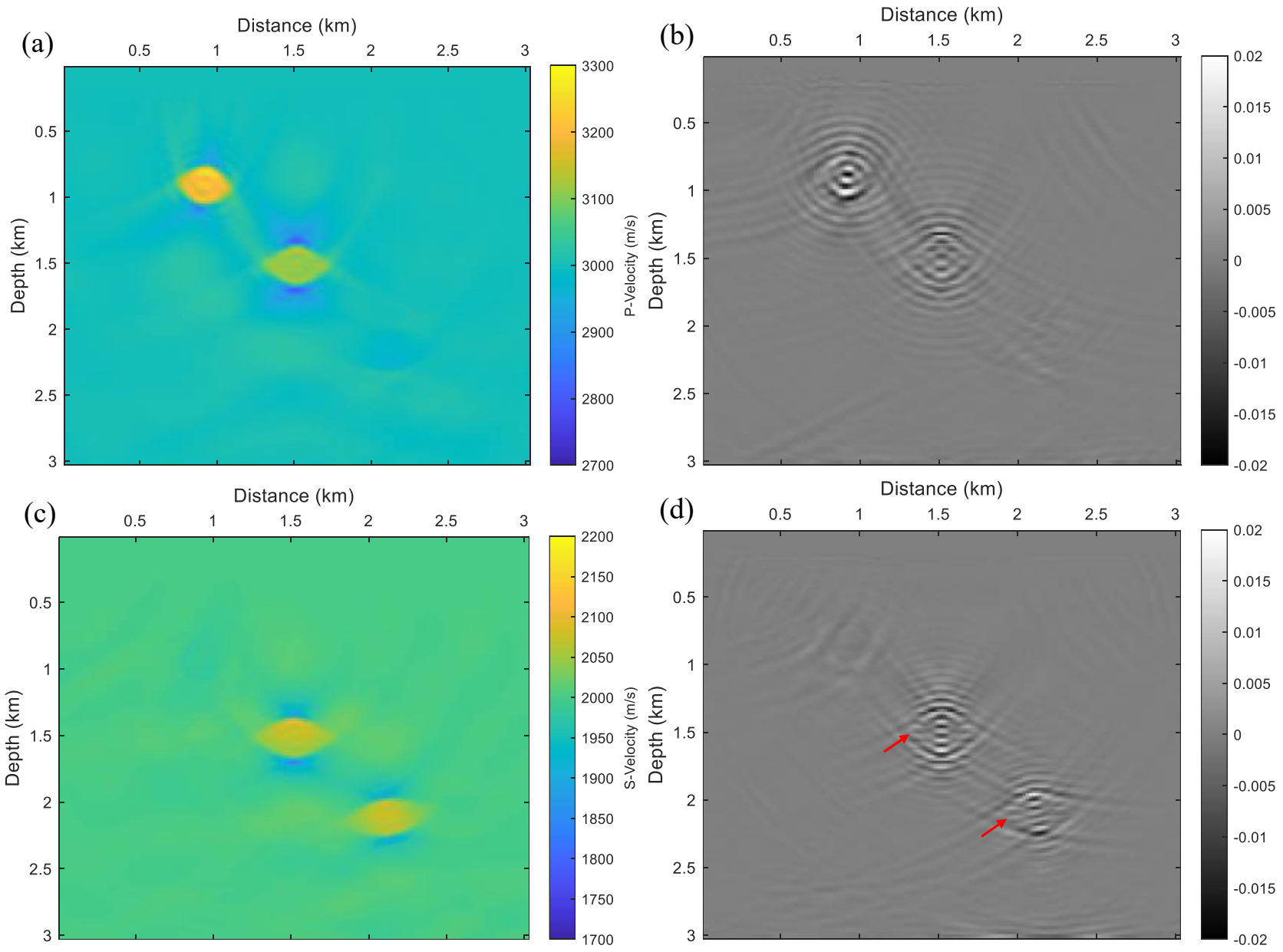

**Figure** 8**.** Two-step inversion of the 2D three-anomaly model. Constant-density EFWI estimates (a) $V_{\mathrm{P}}$ and (c) $V_{\mathrm{S}}$. Subsequent E-LSRTM estimates the scalar reflectivities for (b) P-waves and (d) S-waves. Red arrows in (d) indicate steeply dipping boundaries that are poorly imaged.

Figure 9(a) shows the normalized residual curves for each frequency stage of constant-density EFWI, and Figure 9(b) shows the residual curve for the subsequent 30 iterations of E-LSRTM.

Compared with the E-JMI results in Figure 7, constant-density EFWI generally exhibits a smaller reduction in the normalized residual within each frequency stage for the same low-pass cutoff frequencies and number of iterations. This indicates that E-JMI achieves a greater improvement in waveform fitting in this experiment. A comparison of the inverted models in Figures 6 and 8 further shows that, by simultaneously updating P- and S-wave velocities and vector reflectivities, E-JMI reduces crosstalk artifacts in the velocity models and recovers steeply dipping reflecting boundaries more clearly than the conventional sequential workflow.

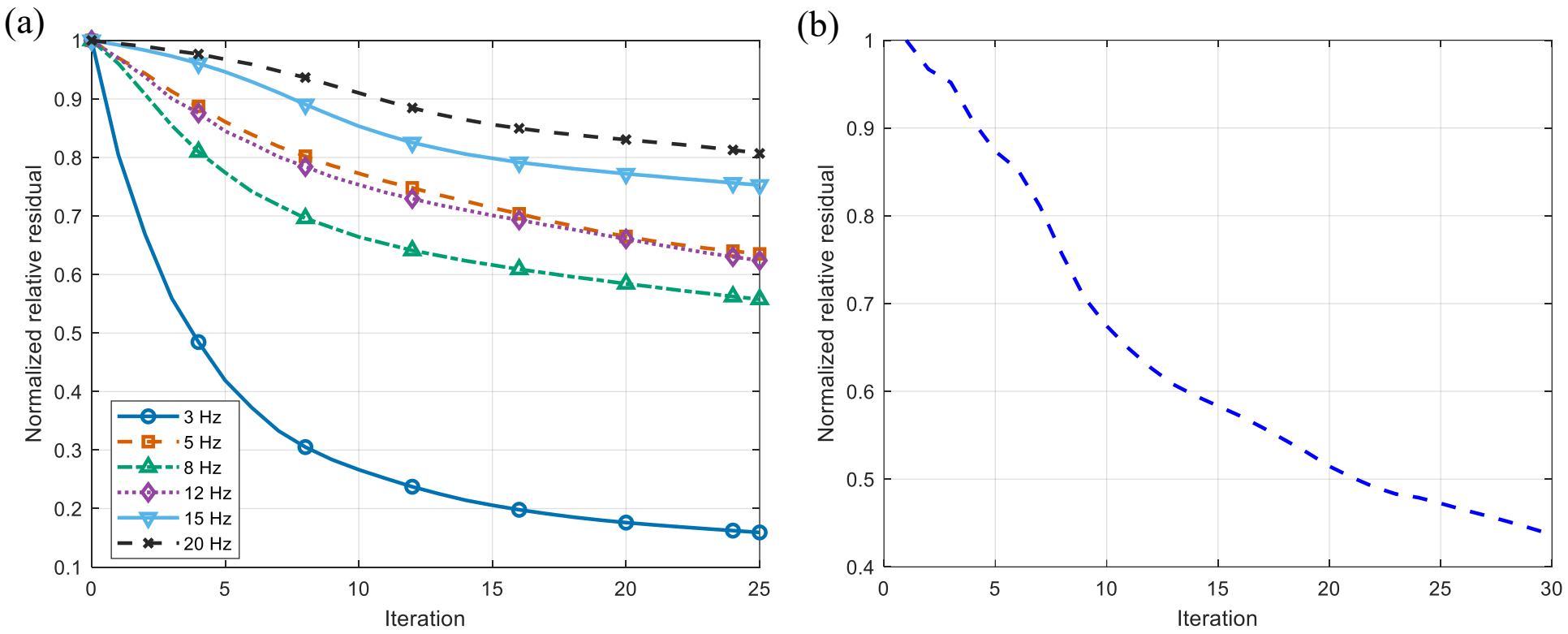

**Figure 9.** Residuals for the three-anomaly model during (a) multiscale constant-density EFWI, normalized by stage, and (b) E-LSRTM with the final EFWI velocities held fixed.

## Inversion of the modified Marmousi model

To evaluate the performance of the proposed method in complex geological settings, we use a modified Marmousi model to compare the ability of six-parameter E-JMI and the conventional sequential workflow combining EFWI and E-LSRTM to recover velocity structures and reflection interfaces. We use the P-wave velocity, S-wave velocity, and density models shown in Figure 1 as the true models. By comparing the inversion results of the two methods in the target region, we assess the recovery of the low-S-wave-velocity anomaly and its corresponding S-wave reflection boundaries and examine whether the anomaly produces spurious responses in the P-wave velocity and P-wave reflectivity models.

The initial P- and S-wave velocity models are obtained by applying Gaussian smoothing to the corresponding true velocity models, as shown in Figures 10(a) and 10(b), respectively. All four components of the P- and S-wave vector reflectivities are initialized to zero in E-JMI.

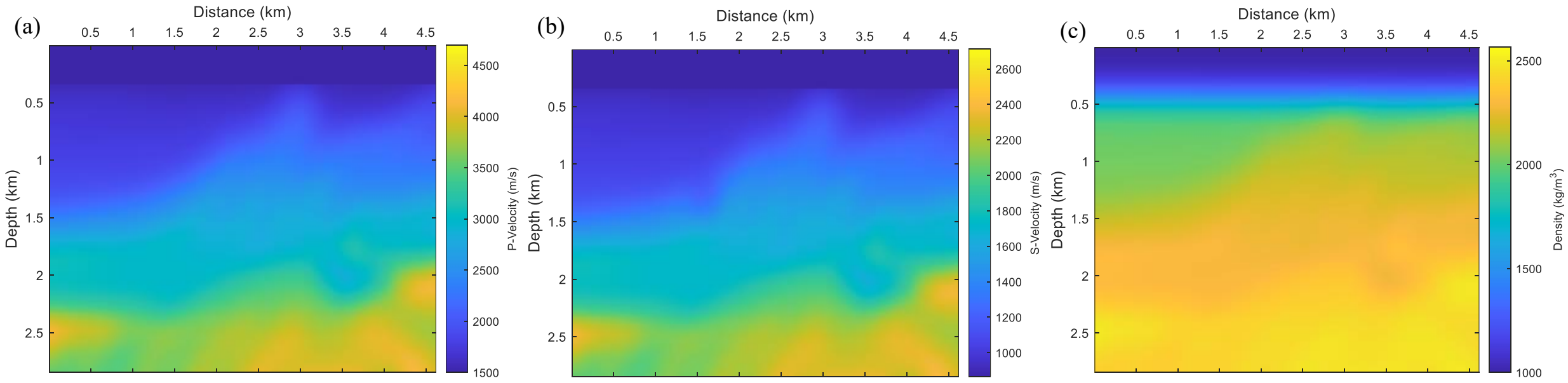

**Figure 10.** Gaussian smoothing of the true elastic parameters of the modified Marmousi model yields the initial (a) P-wave and (b) S-wave velocities for both inversions and (c) the density model held fixed during EFWI.

The model measures 2.84 km × 4.61 km and consists of 284 × 461 grid points with a grid spacing of 10 m in both directions. Using the true P-wave velocity, S-wave velocity, and density models, we generate synthetic seismograms by solving the two-dimensional variable-density elastic wave equations with a tenth-order staggered-grid finite-difference scheme in space. We deploy 93 sources and 461 receivers along the surface at intervals of 50 m and 10 m, respectively. For each shot, all receivers record the horizontal and vertical particle velocity components, with a maximum source–receiver offset of 4.60 km. These components are converted into the momentum components required for E-JMI using the density at each receiver location. We use a Ricker wavelet with a peak frequency of 20 Hz, a temporal sampling interval of 0.5 ms, and a recording time of 5.0 s.

For comparison, we adopt a conventional sequential workflow combining EFWI and E-LSRTM. In conventional EFWI, we hold the background density model obtained by Gaussian smoothing of the true density model [Figure 10(c)] fixed and update only P- and S-wave velocities. The smoothed background density model is introduced to reduce the overall amplitude mismatch between the simulated and observed data and provide a better initial waveform fit for subsequent iterations.

Both conventional EFWI and the proposed six-parameter E-JMI method use the same initial P- and S-wave velocity models and multiscale inversion strategy, with successive low-pass cutoff frequencies of 6, 10, 20, 30, and 40 Hz and a maximum of 25 iterations at each stage. We apply the same sixth-order Butterworth low-pass filter to both the source wavelet and the observed data at each stage. In E-JMI, all four components of the P- and S-wave vector reflectivities are initialized to zero and updated simultaneously with P- and S-wave velocities.

Following conventional EFWI, we use the resulting P- and S-wave velocity models as fixed background models for E-LSRTM. Using the source wavelet and observed data low-pass filtered at 40 Hz, we perform 30 iterations to recover the scalar P- and S-wave reflectivities $R_P$ and $R_S$.

Figures 11 and 12 show the six-parameter E-JMI results obtained using the multiscale strategy on the modified Marmousi model. Figure 11 shows the inversion results for the P-wave parameters. Figures 11(a)–(c), 11(d)–(f), and 11(g)–(i) show the P-wave velocity and the vertical and horizontal components of the P-wave vector reflectivity, respectively. Figure 12 shows the corresponding results for the S-wave parameters. Figures 12(a)–(c), 12(d)–(f), and 12(g)–(i) show the S-wave velocity and the vertical and horizontal components of the S-wave vector reflectivity, respectively. Each set of three panels shows the inversion results at the end of the 0–6, 0–20, and 0–40 Hz stages, respectively.

A comparison with the true Marmousi models and the corresponding vector reflectivities in Figures 1 and 2 shows that the inversion results at the 0–6 Hz stage primarily capture the large-scale velocity structures, while the reflection interfaces remain poorly resolved. As the frequency band progressively expands to 0–20 and 0–40 Hz, finer structural details emerge in both velocity models, and the four vector reflectivity components delineate the corresponding impedance contrasts more clearly. The inclusion of higher-frequency components improves the recovery of both velocity structures and reflection interfaces, bringing their spatial distributions into closer agreement with the true models.

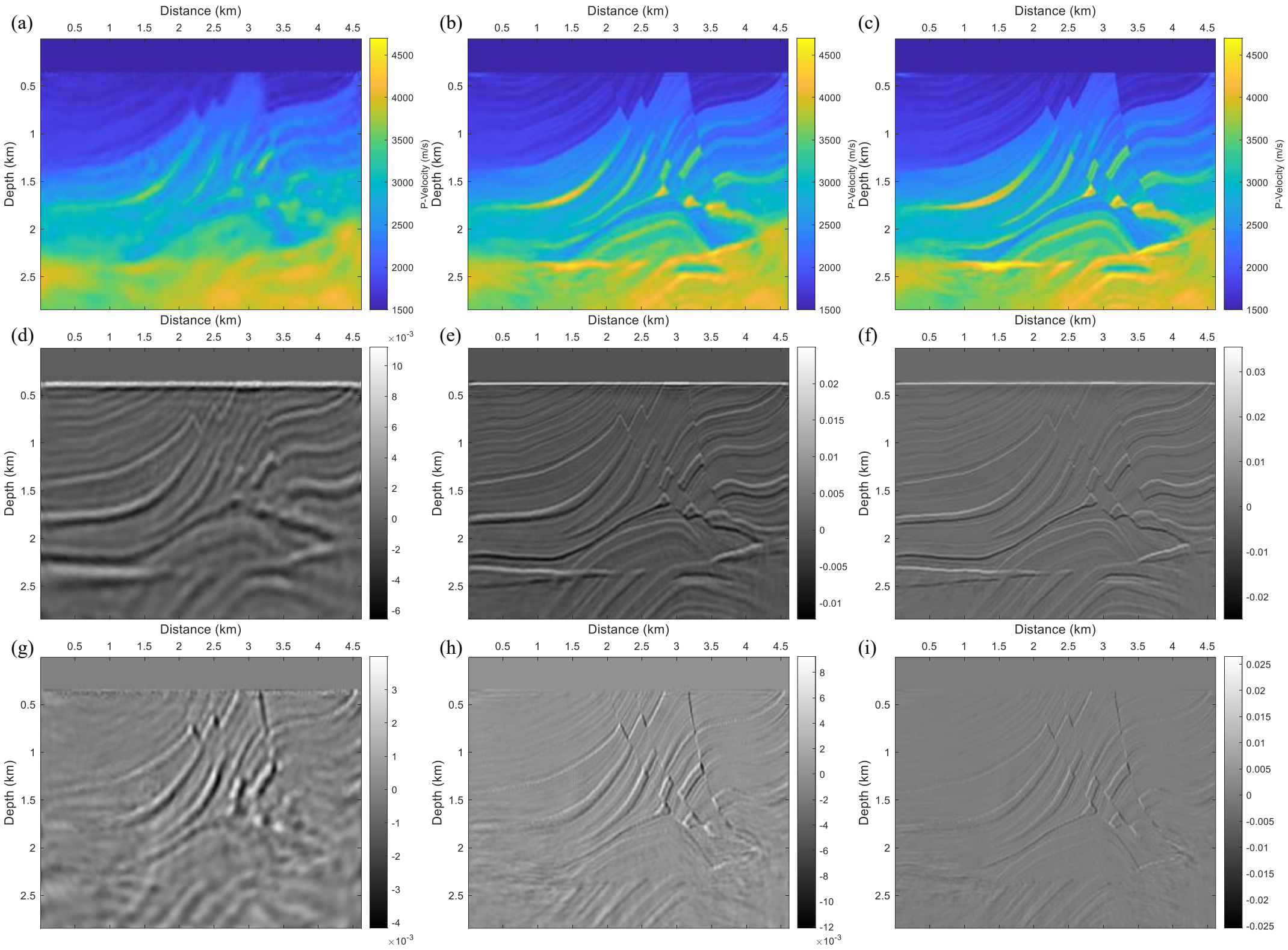

**Figure** 11**.** Multiscale E-JMI estimates of the P-wave parameters for the modified Marmousi model. The rows give (a–c) $V_{\mathrm{P}}$ and the (d–f) vertical and (g–i) horizontal components of P-wave vector reflectivity. From left to right, the columns correspond to the final iterations of the 0–6, 0–20, and 0–40 Hz stages.

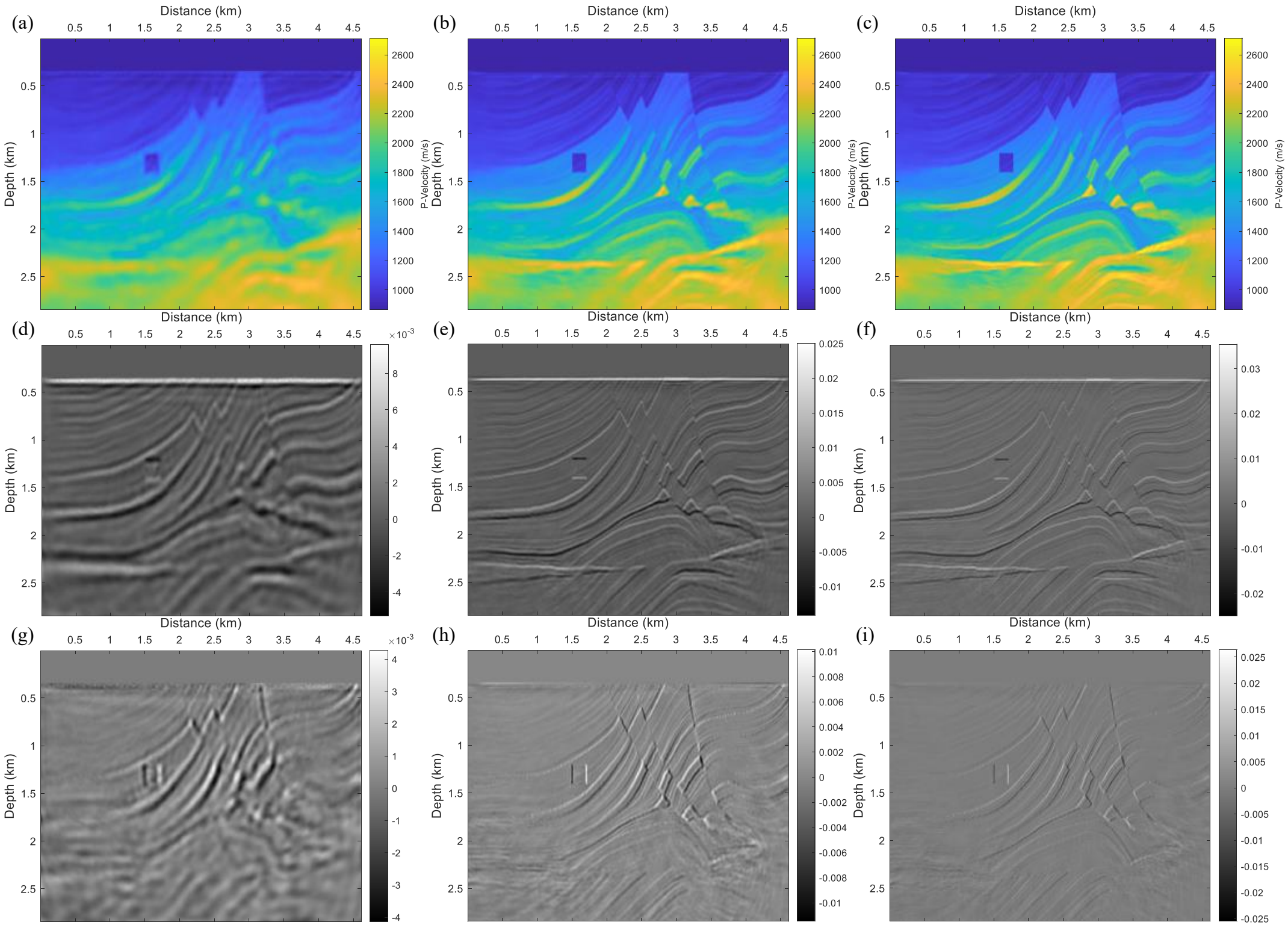

**Figure** 12**.** Multiscale E-JMI estimates of the S-wave parameters for the modified Marmousi model. The rows give (a–c) $V_{\mathrm{S}}$ and the (d–f) vertical and (g–i) horizontal components of S-wave vector reflectivity. From left to right, the columns correspond to the final iterations of the 0–6, 0–20, and 0–40 Hz stages.

Figure 13 shows the normalized residual curves for each frequency stage of E-JMI. Except for the first stage, each stage uses the inversion result from the preceding stage as its initial model. The normalized residual decreases substantially with iteration at every stage, indicating that E-JMI further improves the fit to the observed waveforms within each frequency band as the bandwidth progressively increases. Together with the results in Figures 11 and 12, these observations demonstrate that E-JMI progressively refines P- and S-wave velocity structures and improves the imaging of reflection interfaces within a unified inversion framework.

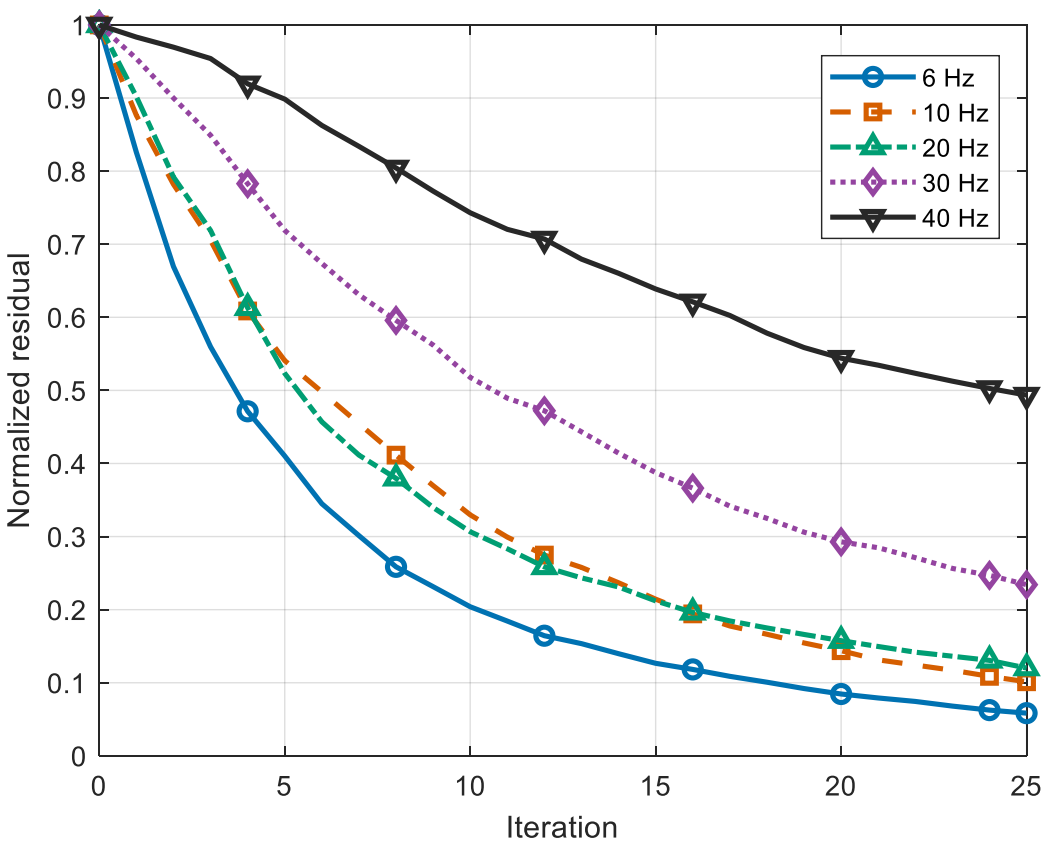

**Figure** 13**.** Convergence of E-JMI for the modified Marmousi model. Each curve gives the normalized residual versus iteration for one frequency band.

Figures 14 and 16 show the inversion results obtained using the conventional sequential workflow combining EFWI and E-LSRTM. Figures 14(a)–(c) and 14(d)–(f) show the P- and S-wave velocity models, respectively, obtained from conventional EFWI with the smoothed background density model held fixed. Each set of three panels shows the inversion results at the end of the 0–6, 0–20, and 0–40 Hz stages, respectively.

Conventional EFWI recovers the low-wavenumber background of both velocity models. However, some fine-scale velocity structures remain poorly resolved as the frequency band progressively expands. Because the fixed, smoothed background density model does not retain local density variations in the true model, velocity updates may partially absorb the waveform residuals arising from density discrepancies, thereby affecting the recovery of both P- and S-wave velocity structures.

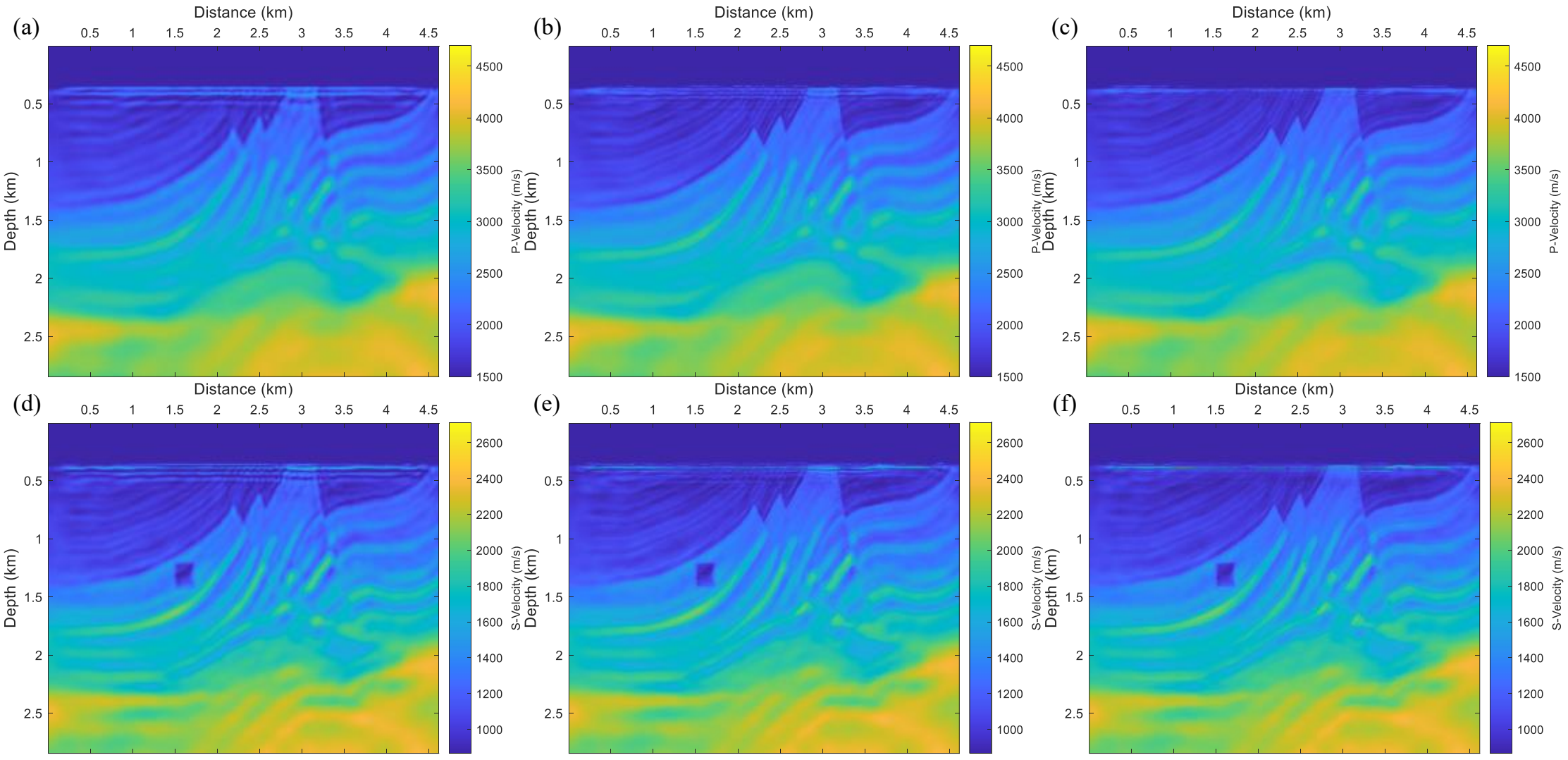

**Figure** 14**.** Estimates of (a–c) $V_P$ and (d–f) $V_S$ from multiscale EFWI for the modified Marmousi model. We hold the smoothed density model fixed throughout. The columns give the final estimates for the 0–6, 0–20, and 0–40 Hz stages, from left to right.

To further compare the ability of the two methods to recover velocity structures, we extract vertical profiles of the inverted P- and S-wave velocities at $x = 3.0$ km and compare them with the true profiles, as shown in Figure 15. Both methods capture the shallow velocity variations well. At greater depths, however, the conventional EFWI profiles deviate more noticeably from the true profiles, whereas the E-JMI profiles show closer agreement. These comparisons indicate that E-JMI provides better estimates of the deep velocity structures at this location in this experiment.

Figures 16(a) and 16(b) show the scalar P- and S-wave reflectivities obtained from E-LSRTM, respectively. Both images recover the major reflection interfaces and clearly delineate the overall geological structures. However, in the region containing the low-S-wave-velocity anomaly outlined by the red box in Figure 16(b), the S-wave reflectivity poorly delineates the steeply dipping boundaries on either side of the anomaly. These boundaries appear less continuous than those imaged by the horizontal component of the S-wave vector reflectivity recovered by E-JMI. E-LSRTM uses fixed background velocities and relies on the first-order Born approximation, which accounts only for singly scattered waves. Consequently, it does not exploit higher-order scattering information, such as that carried by prismatic waves, resulting in poor imaging of the boundaries on either side of the anomaly.

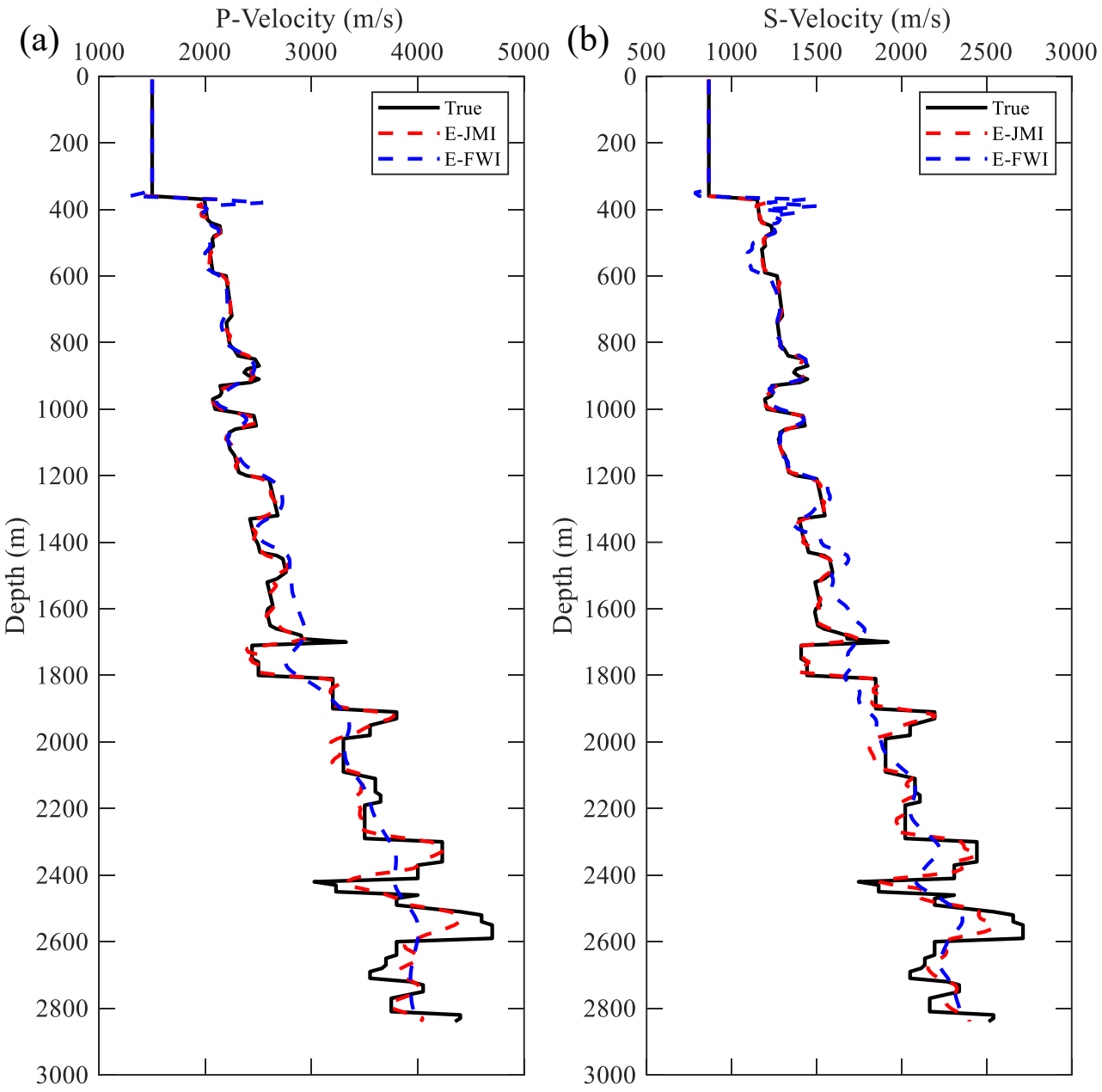

**Figure** 15**.** Vertical profiles of (a) $V_P$ and (b) $V_S$ at $x = 3.0$ km in the modified Marmousi model. The black curves represent the true velocities. The red and blue dashed curves represent E-JMI and EFWI with fixed background density (E-FWI in the legend), respectively.

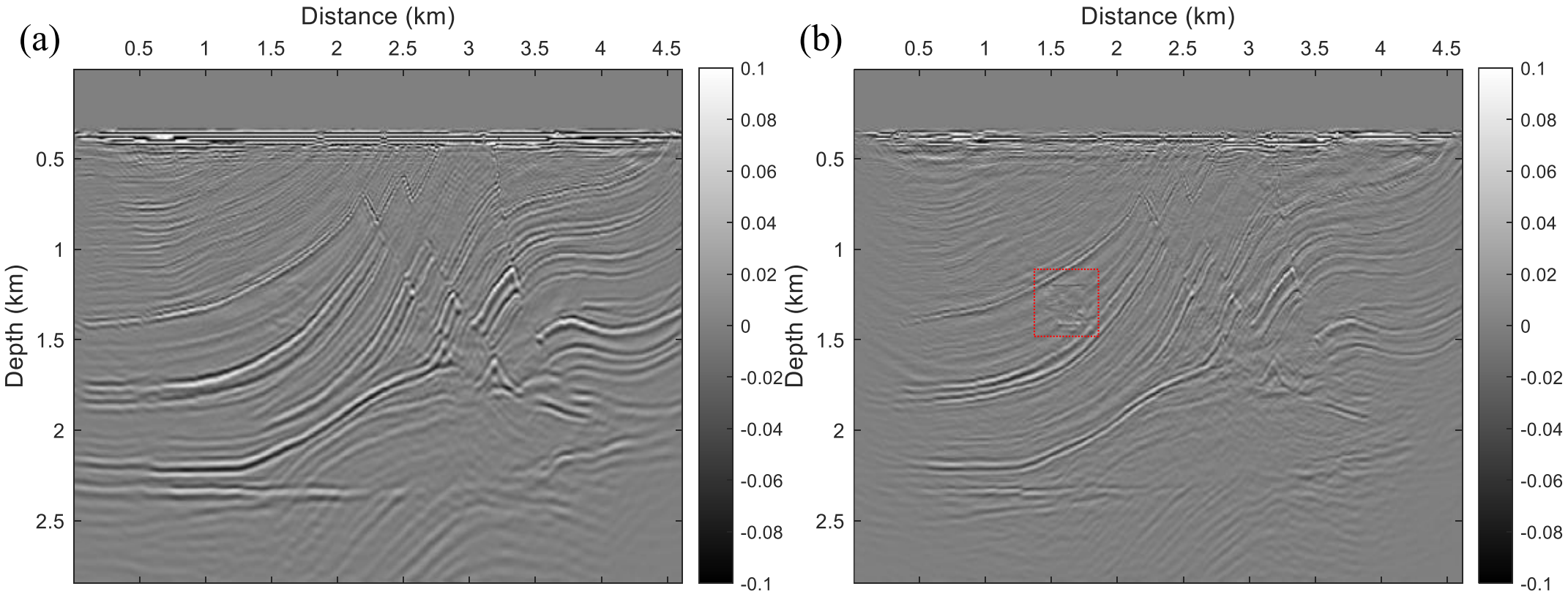

**Figure** 16**.** E-LSRTM images of scalar (a) P-wave and (b) S-wave reflectivity for the modified Marmousi model. The red box in (b) outlines the zone of low S-wave velocity.

Figure 17(a) shows that EFWI with the smoothed background density model held fixed recovers the background velocity structures well at low frequencies. As the low-pass cutoff frequency increases, the reduction in the normalized residual within each stage gradually decreases, and the recovery of fine-scale velocity structures remains limited. As shown in Figure 17(b), E-LSRTM based on the first-order Born approximation explicitly accounts only for single scattering and therefore has difficulty fitting higher-order scattered waves in the observed data. Over the 30 iterations performed in this experiment, the residual decreases only moderately and levels off in the later iterations, with little further reduction.

In contrast, the normalized residual of E-JMI shown in Figure 13 decreases substantially at every frequency stage, indicating that E-JMI continues to improve waveform fitting even at higher frequencies. The velocity profiles and reflectivity images further show that E-JMI yields deep velocity structures that more closely match the true model and more clearly delineates the steeply dipping boundaries on both sides of the low-S-wave-velocity anomaly. The results of the modified Marmousi experiment demonstrate that, under the conditions of this experiment, E-JMI enables simultaneous velocity model building and imaging of reflection interfaces in complex geological settings.

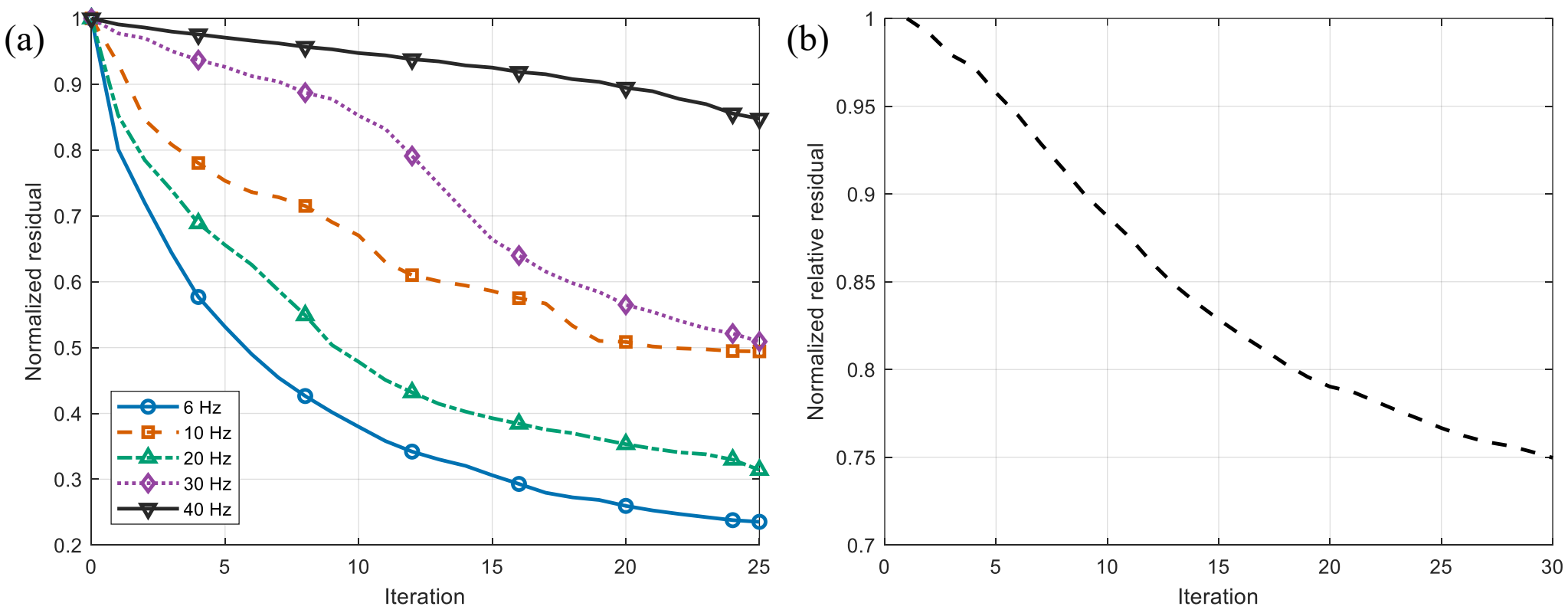

**Figure** 17**.** Convergence of the two-step inversion for the modified Marmousi model. Panel (a) gives the normalized residual for each frequency stage of EFWI with fixed background density. Panel (b) gives the residual over 30 iterations of E-LSRTM with the final EFWI velocities held fixed.

# CONCLUSIONS

We have proposed a two-dimensional elastic joint migration inversion method based on vector reflectivity that simultaneously updates P- and S-wave velocities and the horizontal and vertical components of P- and S-wave vector reflectivities within a unified waveform objective function. To balance the update scales of different parameters and mitigate parameter crosstalk, we construct the initial inverse Hessian approximation for L-BFGS using a local Gauss–Newton Hessian approximation that retains interparameter curvature at each grid point.

Forward modeling on the Marmousi model produces nearly identical horizontal and vertical particle velocity seismograms at the surface using the reparameterized and conventional variable-density elastic wave equations. Compared with the conventional sequential workflow combining EFWI and E-LSRTM, E-JMI recovers both P- and S-wave velocity anomalies well and reduces spurious velocity responses at the locations of nontarget anomalies in the three-anomaly experiment.

In the modified Marmousi experiment, E-JMI yields deep velocity profiles that more closely match the true profiles. The horizontal component of the S-wave vector reflectivity also delineates the steeply dipping boundaries on both sides of the low-S-wave-velocity anomaly more clearly. These synthetic experiments demonstrate that E-JMI enables simultaneous recovery of complex velocity structures and imaging of reflection interfaces within a unified inversion framework, making it a promising method for seismic imaging.

# DATA AND CODE AVAILABILITY

The numerical experiments presented in this study were conducted using synthetic seismic data generated from a three-anomaly model and a modified Marmousi model. Requests for access to the synthetic data and the codes used for forward modeling and inversion may be directed to the corresponding author.

# DECLARATION OF GENERATIVE AI USE

During the preparation of this manuscript, the authors used OpenAI Codex to assist with translation from Chinese into English, language editing, reference verification, and manuscript formatting. The authors take full responsibility for the scientific content and accuracy of the manuscript.

# REFERENCES

Batzle, M. L., and Z. Wang, 1992, Seismic properties of pore fluids: Geophysics, **57**, no. 11, 1396–1408, doi: 10.1190/1.1443207.

Berkhout, A. J., 2014, Review paper: An outlook on the future of seismic imaging, Part III: Joint migration inversion: Geophysical Prospecting, **62**, no. 5, 950–971, doi: 10.1111/1365-2478.12158.

Calderón Agudo, Ò., N. Vieira da Silva, M. Warner, and J. Morgan, 2018, Acoustic full-waveform inversion in an elastic world: Geophysics, **83**, no. 3, R257–R271, doi: 10.1190/geo2017-0063.1.

Castagna, J. P., M. L. Batzle, and R. L. Eastwood, 1985, Relationships between compressional-wave and shear-wave velocities in clastic silicate rocks: Geophysics, **50**, no. 4, 571–581, doi: 10.1190/1.1441933.

Crase, E., C. Wideman, M. Noble, and A. Tarantola, 1992, Nonlinear elastic waveform inversion of land seismic reflection data: Journal of Geophysical Research: Solid Earth, **97**, no. B4, 4685–4703, doi: 10.1029/90JB00832.

Dagnino, D., V. Sallarès, and C. R. Ranero, 2014, Scale- and parameter-adaptive model-based gradient pre-conditioner for elastic full-waveform inversion: Geophysical Journal International, **198**, no. 2, 1130–1142, doi: 10.1093/gji/ggu175.

Demanet, L., P.-D. Létourneau, N. Boumal, H. Calandra, J. Chiu, and S. Snelson, 2012, Matrix probing: A randomized preconditioner for the wave-equation Hessian: Applied and Computational Harmonic Analysis, **32**, no. 2, 155–168, doi: 10.1016/j.acha.2011.03.006.

Feng, Z., and G. T. Schuster, 2017, Elastic least-squares reverse time migration: Geophysics, **82**, no. 2, S143–S157, doi: 10.1190/geo2016-0254.1.

He, W., R.-É. Plessix, and S. Singh, 2018, Parametrization study of the land multiparameter VTI elastic waveform inversion: Geophysical Journal International, **213**, no. 3, 1660–1672, doi: 10.1093/gji/ggy099.

Huang, G., C. Macesanu, F. Liu, J. Ramos-Martinez, D. Whitmore, C. Calderon, and R. Bloor, 2025a, Multiparameter elastic FWI for joint inversion of velocity and reflectivity: 86th EAGE Annual Conference & Exhibition, Extended Abstracts, 1–5, doi: 10.3997/2214-4609.2025101160.

Huang, G., C. Macesanu, F. Liu, J. Ramos-Martínez, C. Calderón-Macías, and D. Whitmore, 2026, Multiparameter elastic full waveform inversion for reservoir interpretation: Manuscript submitted to the 87th EAGE Annual Conference & Exhibition, TGS Technical Library.

Huang, J.-P., Z. Liu, K.-J. Jin, K.-L. Ba, Y.-H. Liu, L.-H. Kong, C. Cui, and C. Li, 2025b, A time-domain multi-parameter elastic full waveform inversion with pseudo-Hessian preconditioning: Applied Geophysics, **22**, no. 3, 660–671, doi: 10.1007/s11770-022-0994-7.

Innanen, K. A., 2014, Seismic AVO and the inverse Hessian in precritical reflection full waveform inversion: Geophysical Journal International, **199**, no. 2, 717–734, doi: 10.1093/gji/ggu291.

Jeong, W., H.-Y. Lee, and D.-J. Min, 2012, Full waveform inversion strategy for density in the frequency domain: Geophysical Journal International, **188**, no. 3, 1221–1242, doi: 10.1111/j.1365-246x.2011.05314.x.

Kamath, N., and I. Tsvankin, 2016, Elastic full-waveform inversion for VTI media: Methodology and sensitivity analysis: Geophysics, **81**, no. 2, C53–C68, doi: 10.1190/geo2014-0586.1.

Köhn, D., D. De Nil, A. Kurzmann, A. Przebindowska, and T. Bohlen, 2012, On the influence of model parametrization in elastic full waveform tomography: Geophysical Journal International, **191**, no. 1, 325–345, doi: 10.1111/j.1365-246X.2012.05633.x.

Liu, D. C., and J. Nocedal, 1989, On the limited memory BFGS method for large scale optimization: Mathematical Programming, **45**, no. 1–3, 503–528, doi: 10.1007/BF01589116.

Liu, F., C. Macesanu, H. Xing, M. Romanenko, G. Zhan, C. Calderón-Macías, and B. Wang, 2025, Elastic full-waveform inversion: Enhance imaging for legacy and modern acquisition: The Leading Edge, **44**, no. 5, 338–343, doi: 10.1190/tle44050338.1.

Liu, Q., S. Beller, W. Lei, D. Peter, and J. Tromp, 2022, Pre-conditioned BFGS-based uncertainty quantification in elastic full-waveform inversion: Geophysical Journal International, **228**, no. 2, 796–815, doi: 10.1093/gji/ggab375.

Macesanu, C., G. Huang, F. Liu, J. Ramos-Martinez, and D. Whitmore, 2026, Elastodynamic modeling and inversion with reflectivity terms: Fifth International Meeting for Applied Geoscience & Energy (IMAGE 2025), Expanded Abstracts, 835–839, doi: 10.1190/image2025-4316320.1.

Métivier, L., R. Brossier, J. Virieux, and S. Operto, 2013, Full waveform inversion and the truncated Newton method: SIAM Journal on Scientific Computing, **35**, no. 2, B401–B437, doi: 10.1137/120877854.

Mora, P., 1987, Nonlinear two-dimensional elastic inversion of multioffset seismic data: Geophysics, **52**, no. 9, 1211–1228, doi: 10.1190/1.1442384.

Mora, P., 1989, Inversion = migration + tomography: Geophysics, **54**, no. 12, 1575–1586, doi: 10.1190/1.1442625.

Oh, J.-W., and T. Alkhalifah, 2016, Elastic orthorhombic anisotropic parameter inversion: An analysis of parameterization: Geophysics, **81**, no. 6, C279–C293, doi: 10.1190/geo2015-0656.1.

Pan, W., Y. Geng, and K. A. Innanen, 2018a, Interparameter trade-off quantification and reduction in isotropic-elastic full-waveform inversion: Synthetic experiments and Hussar land data set application: Geophysical Journal International, **213**, no. 2, 1305–1333, doi: 10.1093/gji/ggy037.

Pan, W., K. A. Innanen, and Y. Geng, 2018b, Elastic full-waveform inversion and parametrization analysis applied to walk-away vertical seismic profile data for unconventional (heavy oil) reservoir characterization: Geophysical Journal International, **213**, no. 3, 1934–1968, doi: 10.1093/gji/ggy087.

Pan, W., K. A. Innanen, Y. Geng, and J. Li, 2019, Interparameter trade-off quantification for isotropic-elastic full-waveform inversion with various model parameterizations: Geophysics, **84**, no. 2, R185–R206, doi: 10.1190/geo2017-0832.1.

Plessix, R.-É., 2006, A review of the adjoint-state method for computing the gradient of a functional with geophysical applications: Geophysical Journal International, **167**, no. 2, 495–503, doi: 10.1111/j.1365-246X.2006.02978.x.

Pratt, R. G., C. Shin, and G. J. Hicks, 1998, Gauss–Newton and full Newton methods in frequency–space seismic waveform inversion: Geophysical Journal International, **133**, no. 2, 341–362, doi: 10.1046/j.1365-246X.1998.00498.x.

Prieux, V., R. Brossier, S. Operto, and J. Virieux, 2013, Multiparameter full waveform inversion of multicomponent ocean-bottom-cable data from the Valhall field. Part 2: Imaging compressive-wave and shear-wave velocities: Geophysical Journal International, **194**, no. 3, 1665–1681, doi: 10.1093/gji/ggt178.

Qu, S., E. Verschuur, and Y. Chen, 2019, Full-waveform inversion and joint migration inversion with an automatic directional total variation constraint: Geophysics, **84**, no. 2, R175–R183, doi: 10.1190/geo2018-0085.1.

Qu, S., and D. J. Verschuur, 2023, An effective scheme of joint migration inversion in the pseudo-time domain: Geophysical Prospecting, **71**, no. 2, 191–205, doi: 10.1111/1365-2478.13296.

Qu, Y., J. Li, J. Huang, and Z. Li, 2018, Elastic least-squares reverse time migration with velocities and density perturbation: Geophysical Journal International, **212**, no. 2, 1033–1056, doi: 10.1093/gji/ggx468.

Ren, Z., and Y. Liu, 2016, A hierarchical elastic full-waveform inversion scheme based on wavefield separation and the multistep-length approach: Geophysics, **81**, no. 3, R99–R123, doi: 10.1190/geo2015-0431.1.

Sears, T. J., S. C. Singh, and P. J. Barton, 2008, Elastic full waveform inversion of multi-component OBC seismic data: Geophysical Prospecting, **56**, no. 6, 843–862, doi: 10.1111/j.1365-2478.2008.00692.x.

Sears, T. J., P. J. Barton, and S. C. Singh, 2010, Elastic full waveform inversion of multicomponent ocean-bottom cable seismic data: Application to Alba Field, U. K. North Sea: Geophysics, **75**, no. 6, R109–R119, doi: 10.1190/1.3484097.

Sheen, D.-H., K. Tuncay, C.-E. Baag, and P. J. Ortoleva, 2006, Time domain Gauss-Newton seismic waveform inversion in elastic media: Geophysical Journal International, **167**, no. 3, 1373–1384, doi: 10.1111/j.1365-246x.2006.03162.x.

Sun, M., J. Yang, L. Dong, Y. Liu, and C. Huang, 2017, Density reconstruction in multiparameter elastic full-waveform inversion: Journal of Geophysics and Engineering, **14**, no. 6, 1445–1462, doi: 10.1088/1742-2140/aa93b0.

Tarantola, A., 1984, Inversion of seismic reflection data in the acoustic approximation: Geophysics, **49**, no. 8, 1259–1266, doi: 10.1190/1.1441754.

Tarantola, A., 1986, A strategy for nonlinear elastic inversion of seismic reflection data: Geophysics, **51**, no. 10, 1893–1903, doi: 10.1190/1.1442046.

Vigh, D., K. Jiao, D. Watts, and D. Sun, 2014, Elastic full-waveform inversion application using multicomponent measurements of seismic data collection: Geophysics, **79**, no. 2, R63–R77, doi: 10.1190/geo2013-0055.1.

Virieux, J., and S. Operto, 2009, An overview of full-waveform inversion in exploration geophysics: Geophysics, **74**, no. 6, WCC1–WCC26, doi: 10.1190/1.3238367.

Wang, T. F., and J. B. Cheng, 2017, Elastic full waveform inversion based on mode decomposition: The approach and mechanism: Geophysical Journal International, **209**, no. 2, 606–622, doi: 10.1093/gji/ggx038.

Wang, Y., L. Dong, Y. Liu, and J. Yang, 2016, 2D frequency-domain elastic full-waveform inversion using the block-diagonal pseudo-Hessian approximation: Geophysics, **81**, no. 5, R247–R259, doi: 10.1190/geo2015-0678.1.

Whitmore, N. D., J. Ramos-Martinez, Y. Yang, and A. A. Valenciano, 2020, Seismic modeling with vector reflectivity: 90th Annual International Meeting, SEG, Expanded Abstracts, 2709–2713, doi: 10.1190/segam2020-3424516.1.

Wu, B., G. Yao, Q. Zheng, F. Niu, and D. Wu, 2025, Improved elastic full-waveform inversion of ocean bottom node data: Geophysical Prospecting, **73**, no. 3, 923–941, doi: 10.1111/1365-2478.13601.

Wu, H., S. Zhang, X. Dong, H. Zhu, and S. Lu, 2024, Joint migration inversion based on a full-wavefield acoustic wave equation with vector reflectivity: IEEE Transactions on Geoscience and Remote Sensing, **62**, 1–11, doi: 10.1109/tgrs.2024.3349608.

Xu, K., and G. A. McMechan, 2014, 2D frequency-domain elastic full-waveform inversion using time-domain modeling and a multistep-length gradient approach: Geophysics, **79**, no. 2, R41–R53, doi: 10.1190/geo2013-0134.1.

Xu, S., D. Wang, F. Chen, G. Lambaré, and Y. Zhang, 2012, Inversion on reflected seismic wave: 82nd Annual International Meeting, SEG, Expanded Abstracts, 1–7, doi: 10.1190/segam2012-1473.1.

Yang, Y., J. Ramos-Martinez, D. Whitmore, G. Huang, and N. Chemingui, 2021, Simultaneous velocity and reflectivity inversion: FWI + LSRTM: 82nd EAGE Annual Conference & Exhibition, Extended Abstracts, 1–5, doi: 10.3997/2214-4609.202113278.

Zhong, Y., H. Gu, Y. Liu, K. Xu, and Q. Mao, 2022, Elastic full waveform inversion based on decoupled wave equations: Journal of Applied Geophysics, **204**, 104740, doi: 10.1016/j.jappgeo.2022.104740.

Zu, G., P. Song, J. Tan, J. Sun, G. Liu, and D. Liu, 2026, Adaptive local Gauss–Newton based inverse Hessian preconditioning for elastic full-waveform inversion: Geophysical Journal International, **247**, no. 1, ggag299, doi: 10.1093/gji/ggag299.